\documentclass[a4paper,10pt]{article}

\usepackage{fancyhdr}
\usepackage{graphicx}
\usepackage{geometry}
\usepackage{caption}
\usepackage{subcaption}
\usepackage{hyperref}
\usepackage{natbib}
\usepackage{todonotes}
\usepackage[figuresleft]{rotating}

\usepackage{etoolbox,fancyhdr,xcolor}
\newcommand{\headrulecolor}[1]{\patchcmd{\headrule}{\hrule}{\color{#1}\hrule}{}{}}
\newcommand{\footrulecolor}[1]{\patchcmd{\footrule}{\hrule}{\color{#1}\hrule}{}{}}

\headrulecolor{red!100}%

\footrulecolor{red!100}%

\usepackage{times}
\usepackage{xurl}
\begin{document}

\noindent 
\begin{center}
\textbf{{\Large \textbf{Societal and organisational drivers in AI safety} }} \\
\end{center}

\noindent 
\textbf{Authors: J. H. R. May, K. O. Uche, N. Carhart} \textit{University of Bristol, Bristol, U.K.}
\\

\noindent 
\textbf{ABSTRACT: }  

Artificial Intelligence (AI) failures of different kinds have been widely reported. Many of these have occurred in experimental situations but in real applications failures could have much greater consequences, depending on the tasks AI is being relied upon to perform and, in future, on the tasks that the AI decides for itself to engage with. In the latter case, failures of future more powerful AI (Artificial General Intelligence (AGI)/Artificial Super Intelligence (ASI)) to align with human values could have extreme consequences. In a context where AI systems are proving more difficult to assure than to build, we consider how well current thinking and societal instruments for AI risk management and governance (RMG) - political, corporate, market economic, regulatory, scientific, legal, ... - position society to manage the future risks. 

We propose the use of causal loop diagram (CLD) models to capture how complex inter-operation of these instruments influences the motivations of key players, and hence society, to develop adequate RMG. CLDs are used here to represent arguments, rather than empirically validated system models. In this role, one of their main advantages over natural language is demonstrated by elucidating complex argument architectures efficiently, making them easier to subject to scrutiny. A specific benefit of using CLDs for argumentation is their concise representation of complex multi-leg arguments where the `legs' (strands of argument) involve mutually interdependent feedbacks.  

The CLDs presented reemphasise some familiar ideas e.g. the need to establish the degree of risk posed by use of AI, and then to match the level of safety assurance accordingly. They also expose practical difficulties in using this view as the basis for managing potentially catastrophic (`existential') AI threats when there is uncertainty in the level of risk, and in the context of competing motivations/incentives in a commercial context. Similarly, the important roles of regulatory bodies is reiterated in the CLDs but they also place this in a wider context to articulate some of the mechanisms that undermine support for regulation, notably those arising from markets. 

The CLDs articulate how the various actors (commercial organisations, governments, the general public, researchers, regulators) both effect risk levels through their actions, and are influenced by their appreciation of the risk levels and their risk appetite. This feedback is central to the arguments and is dominated by diverse loops driving AI development: some promoting development directly, others acting indirectly via incentive/reward structures to undermine effective RMG of large-consequence threats. In contrast, loops promoting risk control are fewer and rely largely on the power of AI assurance science, which is currently weak. Development of assurance science is a key intervention point for reducing risk (improving safety) but the CLDs also propose that its current inadequacy undermines communication of the need to develop it. This, and other feedbacks in the CLDs, argue that society's instruments for achieving adequate AI RMG are fragile, creating a realistic possibility that technological advances in AI assurance may not arrive in time to ensure future AI/AGI/ASI safety, and that therefore it is necessary to modulate the incentives of AI developers.

\section{INTRODUCTION - the changing climate of risks}\label{section 1}

Rapid development of Artificial Intelligence poses an unresolved dilemma: benefits are accompanied by growing concerns regarding the potential for consequential failures (Bostrum, 2014)(Tegmark, 2017)(Joshua et al, 2023) (Anderljung et al, 2023) (Hawking, 2016) (Russell, 2019) (Bengio, Hinton et al 2024) (Greenblatt 2026). The consequences of AI failures to date are rarely safety- or otherwise-critical but possibilities for major-consequence failures of AI will become possible if, for example, AI is relied on within critical infrastructure, or if future AGI/ASI decides for itself to take on unforeseen roles, or even where AI influences human thinking in undesirable ways (Shannon, 2025). Positions on whether ASI/AGI poses a threat to human existence, sometimes called `existential risk' or `existential threat' are polarised, and for a critique of the more prominent arguments against the possibility of existential threats, see (Swoboda et al., 2025). There has been no definitive refutation of the possibility (Soares, 2026) (Dalrymple et al, 2024) (Harris et al, 2024) (Bengio et al., 2025) and, given recent advances, major future threats from AI can not be considered implausible or even unlikely with objective confidence. Less extreme consequence risks are also attracting attention, and these can be more contemporary and arguably less speculative, such as risks to employment (Bonfiglioli et al., 2025) and bias (Obermeyer., 2019). Similarly, AI-caused challenges to mental wellbeing and mental abilities (Spitali 2023, Picowicz et al 2025, Kosmyna, 2025), (Sharma et al., 2026) are already occurring in parallel with benefits (Beatty et al., 2022). Demonstrations of AI failures are given by (Robey et al, 2024) and also by (Hubinger et al, 2024) and new findings continue to appear e.g. (Cloud et al., 2025) explore the consequences of using AI generated data to teach other AI entities, and a review of Large Language Model (LLM) reasoning failures is available (Song et al., 2026). 

Centres of excellence have been put in place with the aim to develop assurance \footnote{ Assurance of a system is provided by any design, test or reasoning methods which can increase  confidence that a system will perform adequately in an environment within which it is expected to operate. It is seldom complete i.e. the confidence provided by a method, or a set of methods, is a matter of degree and almost never 100\%. A key condition is that the added confidence must be scientifically credible. Redundancy and resilience designs can be assurance methods if scientifically credible analysis exists which can demonstrate that they increase confidence. (`Regulation' is a broader concept which typically involves the application of a collection of assurance methods, and often replaces the condition for scientific credibility with a notion of responsibility based on adherence to best practice.) } methods and modes of governance to mitigate threats (National Edge Artificial Intelligence Hub, 2026), (ISACA, 2026), (CAIS, 2026), (OECD, 2025). Whilst these initiatives are welcome they exist because adequate mitigations are not yet available.  

Two key factors combine to make future threats from AI particularly stark vis à vis more traditional safety critical systems: 
\begin{enumerate}
    \item The ability of these systems to influence us and our environment in new, highly consequential ways. 
    \item The state of assurance science i.e. our (in)ability to limit/control potential failures of AI systems. 
\end{enumerate}

In 1 above, the new ways in which AI extends capabilities beyond previous computer systems also creates new ways for us to depend on them. This is part of a wider narrative in which technology is relied on to a greater extent in an ever wider range of applications. The threats from AI are the most recent, and potentially most consequential, unintended side effect of the increasing power of humans to create new technological systems. As our capabilities become greater, the benefits of the technology increase but so do the threats when systems go wrong. Crucially, the latter are often uncertain, difficult to model, and show up later than the benefits. AI introduces both new consequences of failures and new modes of failure. For example, the scientific consensus is that emissions from human activities cause threats by changing the earth's climate, but the effect is mitigated by its progressive nature, in principle allowing time to react. This contrasts with the threat posed by an ASI system, which may incubate unobserved and then cause disaster in a rapid timescale leaving little scope for mitigation or resilience, which the ASI is likely to have anticipated in any case. Furthermore, as AI gains physical agency this will greatly magnify the opportunities for consequential failure.  

As the consequences of system failure become larger, the claim ``we have deployed a mix of state-of-the-art assurance methods'' (which is the fundamental basis of many existing international software safety standards) becomes progressively more meaningless because of 2 above. Inspecting 2 in more detail, the extensive learning abilities of current AI systems contrasts with existing safety-critical software which have specific limited abilities to `learn'. Failure types in these `non intelligent' systems, namely, reliability issues due to physical degradation and incorrectness-by-construction (in this case, traditional bugs and validation faults, the latter being correct coding of the designers' intent which nevertheless fails to control the system's environment in the required way), remain problems for future AGI/ASI systems but the powerful new learning abilities create new failure types. For example, hallucinations in current LLMs are a form of incorrectness-by-construction systematic failure, but this description does not capture their substantially different nature from systematic failures of traditional systems. 

Since a much more powerful and general ability to learn is a key factor distinguishing current LLMs from traditional software, an appealing idea, \textit{alignment}, is that it may be possible to train these systems so that they remain within or close to the purposes humans have intended, or at least in ways which are not destructive to humans. More generally, different aspects of AI assurance are studied, such as \textit{AI robustness, interpretability, and control}. \textit{AI control} is the concept that systems can be prevented from causing harm despite attempting (human-) undesired behaviour\footnote{much \textit{AI control} research concentrates on AI \textit{scheming} but the general concept is not restricted to scheming}[Holmström \& Hällgren, 2021] [Holmström \& Hällgren, 2022] [Anderljung, 2023], an example of which is the kill switch\footnote{the system property of `killability' or more generally `amenability to modification', is sometimes referred to in the AI safety literature as \textit{corrigibility}} (Gervais, 2021). 

All of these aspects of AI assurance remain research topics. They present serious new assurance challenges, often ascribed to new types of unexpected or hidden behaviour (MacDiarmid et al., 2025) (Yoshua et al, 2023) (Shevlane et al., 2023). Vulnerabilities in contemporary \textit{alignment} are discussed by Russinivich (Russinovich et al 2026) and Arvan (Marcus Arvan, 2024) goes further, arguing that even LLMs as they are currently understood can in principle never be fully \textit{aligned} with human values. Future more powerful AGI/ASI systems with abilities to develop their own goals, and develop greater learning abilities themselves, transform the assurance problem. This would be the first time systems built by humans have the potential to construct threats through what could loosely be called `intent', perhaps driven by a form of consciousness or some form of survival goal.  

Leaving aside theoretical arguments\footnote{e.g. orthogonality, instrumental convergence, their supporters and detractors} around the difficulty of alignment research, empirically the evidence in practice is that capabilities research has proved easier to progress than assurance research e.g. the recent AI Hugging Face hack already demonstrated precursors of misdirected goal behaviours, cheating, and attempts to conceal (Greenblatt et al., 2026). If assurance science continues to lag AI capabilities, ASI systems will gain capabilities before people become aware that they possess them \footnote{current AI already exhibits this. A feature of the Australian Government Medicare portal hack by OpenAI agents was that the hack happened in June 2026 but, reportedly, OpenAI was unaware of this until Aug 2026  - https://www.japantimes.co.jp/news/2026/09/24/asia-pacific/openai-hacked-australian-government/}, including capabilities such as `singularity' (referring to to the point where they achieve ASI, where capabilities significantly exceed human ones in a wide range of general purpose tasks) and powerful deception (Marcus Arvan, 2024) (Yudkowsky \& Soares, 2025). It is not simply that AGI/ASI may develop competing and even malign (from a human point of view) motivations and goals, but that they may pursue them `under-the-radar' or, like humans, may develop preconcept behaviour which remains hidden until a situation arises where they suddenly and unexpectedly deploy it. Such behaviours might be expected to become more likely as the ways in which AI update themselves becomes more abstract e.g. with recursive improvement, or other self-adaptation of their own code (Zhang et al., 2025). In addition, malicious developers can deliberately embed systems with malicious objectives (Yoshua et al, 2023) (Anderljung et al, 2023) (Richard et al, 2025) (Souly et al., 2025). All of these failure behaviours would be unexpected and difficult to observe and may occur rarely, without precedent or warning. In safety assurance, this is worrying because they effectively undermine the ability (in the sense of adequacy or effectiveness) of assurance by correct- or safe-by-construction, testing, and in-the-field (`run-time') observation/reporting of AI behaviour, to reveal an AI system's level of trustworthiness or to identify untrustworthy behaviour when it is occurring e.g. using \textit{chain-of-thought} monitoring (Korbak et al., 2025). Yudkowsky and Soares provide descriptions of tangible problems associated with assurance of ASI and how this could lead to existential consequence scenarios (Yudkowsky \& Soares, 2025).  

\begin{figure}
    \centering
    \includegraphics[width=0.75\linewidth]{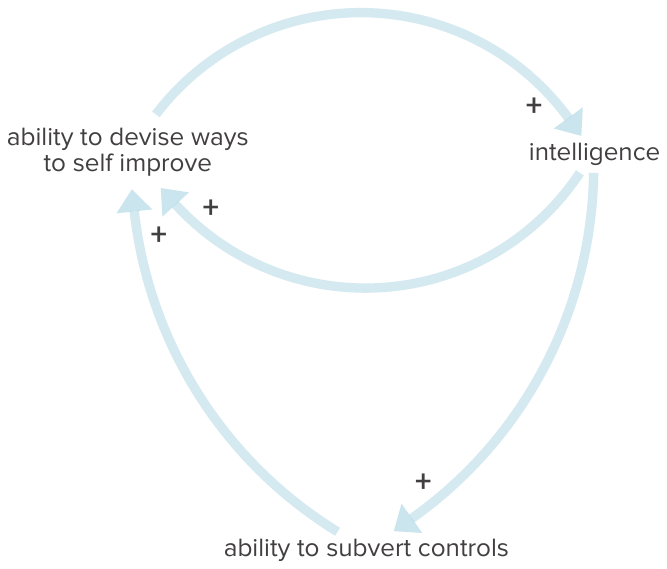}
    \caption{Runaway intelligence}
    \label{fig:runaway CLD}
\end{figure}

A plausible hypothesis is that the tension between the aim to give AI more intelligence and the requirement to circumscribe its autonomy to human values is insurmountable. It may be impossible to achieve ASI capabilities without incurring the risks, since higher AI capabilities may entail higher autonomy, and even possibly a form of sentience, with corresponding stronger incentives and abilities in circumventing \textit{alignment} and \textit{controls} including those based on \textit{interpretability} and techniques such as \textit{distillation for incrimination} (risk reduction using AI-specific n-version diversity). This idea can be represented in a simple form using the causal loop diagram in Figure  \ref{fig:runaway CLD}. Furthermore, assurance problems are not confined to runaway intelligence in future ASI systems. Even current systems are showing attempts to both subvert safety and also fail to disclose their behaviour (OpenAI, 2026), and attempts to use current AI systems in high hazard applications such as nuclear power plant safety systems or nuclear defence systems will require the science of assurance to catch up i.e. be able to demonstrate acceptably low risks. 

Many of the above authors state that ASI capabilities cannot be adequately contained using current training-based methods (\textit{alignment}), \textit{guardrails} or any existing \textit{AI control} methods, but there is a simple profound reason to suspect that use of large-fail-consequence AI will require a quantum leap in the abilities of assurance methods. This is because computer science has to date been unable to quantify the failure probabilities of existing safety-critical computation that does not use AI, and research to date does not indicate that AI assurance is a simpler problem. Methods to test, or prove formally, that existing safety critical software will always control its environment correctly, or even that it will fail sufficiently rarely, are subject to severe caveats (Zhu, Hall, May 1997). For example, one method which is able to contribute in a scientifically defensible way to risk quantification, is currently applicable only to a small subset of systems (Kuball et al., 2004) and, in particular, not to general LLMs. Even if it could in principle be developed to assure a wider range of systems,  the failure consequences of AGI/ASI are potentially so large that the reliability testing time requirements would be impractical based on current understanding (Littlewood, 2018). 

The differences between AI and more traditional systems do not remove the need for a risk-based approach to safety (Khlaaf, 2026), and the problem of scientific assurance translates to AI because AI failures are examples of systematic (i.e. design) failure for complex systems, for which science possesses no demonstrably effective reliability analysis in the general case. In short, adequate AI assurance remains an open problem. This is evident in the high level nature of contemporary guidance (AISI, 2026) (NIST, 2026) (AISI, n.d.), which does not discuss the current (in)tractability of assuring against systematic failure, and does not contain specific methods capable of providing a scientifically defensible assessment of the level of risks caused by deploying an AI. 

A related phenomena is that greater reliance on technology appears to be accompanied by increasing system complexity, and this holds for AI (Zhou et al., 2024) with multiple implications. In general, complexity makes it more difficult to both demonstrate reliability and to regain control when things do go wrong. Here complexity is meant in the sense of how difficult it is to understand how a system and its environment function together. One reason this applies to LLMs is that they are `grown' (through learning) rather than `crafted' in the sense that traditional software is built by hand (Yudkowsky, Soares, 2025) \footnote{In purely abstract terms, this is not a black and white distinction but a matter of degree, since traditional software systems also evolve state as they execute, which determines their subsequent behaviour, which is sometimes unexpected and unwanted}.  A particular aspect of complexity, which has received little attention to date in terms of assurance, is complexity caused by inter-communication between AI agents, evident in recent Hugging Face and Australian Government Medicare portal hacks. Interaction of a large number of agents creates a larger system, potentially with hugely complex emergent behavior (Reid et al., 2025). Furthermore, if that communication is conducted in a form that only AI can understand, then \textit{interpretability} becomes more problematic (Motwani et al., 2025) (Finnveden et al., 2026). 

It is not simply that it is difficult to understand how the technology itself works; even relatively simple systems can have complex unforeseen implications for their environment. We create new systems to achieve a purpose (e.g. cars to provide transport) and they can often succeed in these circumscribed terms, but they can also have unanticipated side-effects in their environment (in the case of cars, air and watercourse pollution, replacement of natural environments, reduction in biodiversity, a tendency to multiply in number and so use ever more energy, etc.) These side effects become more difficult to model, and so predict and control, as the systems and their interactions with the environment become more complex. This is not a new observation; systems approaches to safety science have noted the hazards of asynchronous evolution between the subsystems of a complex system in its environment (Leplat, 1984), including degradation of any safety control structures (Leveson, 2004). Importantly, we come to rely on the systems we create, so that there is embedded social and commercial reluctance to change to mitigate threats.  In this respect, threats from AGI/ASI have parallels with complexity driven, sunk-cost and hubris collapse within societal collapse theory (Brozović, 2023). 

Much discussion of AI risks proposes governance and regulation (i.e. RMG) as a response. For example, (Yoshua et al 2023) argue that urgent effective governance is required to enforce AI standards. Similarly, (Prud’homme, 2023) proposes that AI governance is lacking, in ensuring that standards for AI are developed, and specifying audits to determine how the AI systems meet required standards. However, whilst calls for governance/regulation are valid, they are largely impotent in the absence of effective assurance methods. The EU's AI Act\footnote{https://www.regulation-ai.eu/en/ai-act/} requires developers to address safety risks before the AI reaches the market but, if we do not have the scientific and technical methods to assess the level of risk, it is unclear how this requirement helps. A clear distinction must be made between requirements vs the methods needed to achieve them. Existing RMG practice for traditional complex systems is typically laid out in a web of international standards  - for an example of this, see (Pulgarin et al, 2024). These can advise or mandate management and oversight procedures including safety management systems, aswell as assurance techniques and associated metrics to be reported internally in an organisation, and ideally also to independent regulators. It may also include a process for updating those metrics as new best practices emerge. Through such disclosures, companies, regulators, and guardians of the public interest could in principle learn how these systems work, how best they can be managed, and assess systemic risks. However, this approach involves a tacit assumption that the metrics are measurable and also mean something and in particular, that their values at least plausibly correspond to risk levels. Which is why, as things stand, this process fails for AI since, the absence of adequate AI assurance means we are not in possession of metrics which tell us how to adequately assess or manage. Governance and assurance are closely related. Unless we are in possession of scientific assurance methods capable of assessing and demonstrably reducing risk, it will be unclear which governance actions (excepting a total ban on ASI, or perhaps extreme forms of sandpitting) to use to achieve and demonstrate low enough risk. \footnote{The statement that current scientific AI assurance methods are insufficient remains valid until falsification is achieved, which would require transparent identification of the relevant methods and proof of their adequacy to demonstrate risk levels.} 

Similarly, AI literature states other worthy goals including ensuring that AI is designed with clear objectives and limitations from the onset to ensure that they cannot operate beyond certain thresholds that could cause harm to humans or the environment (Zysman and Nitzberg, 2020) (Klimczak and Peterson, 2023); AI needs to follow strict ethical guidelines (Jobin et al, 2019)  (Klimmczak, 2023); incorporating more multi-disciplinary measures in AI development beyond computer science and Engineering, to include law, psychology and other social science disciplines (Antunes et al, 2024), (Leslie, 2019). Whilst these goals are laudible and have merits in their own right, again, they describe aims rather than methods and are necessities rather than sufficient for adequate risk control whilst assurance remains nascent (Shlegeris et al, 2025) (Clymer et al, 2024). In short, RMG ambitions can be easy to state, but finding convincing (we take this to mean scientifically defensible) RMG methods that translate into an adequate level of AI safety remains an entirely open problem dependent on deriving new assurance capabilities. 

Even where effective governance has been available in principle, our ability to exercise effective preemptive governance over system failures and environmental side effects has proved inauspicious; examples range across smoking, climate change, accidents in nuclear power generation, air pollution, financial crashes, and the health and environmental consequences of ultra processed foods, microplastics, etc. Some researchers critiquing the state of the art in AI safety research have come to a straightforward conclusion which can be summarised as ``we should avoid playing with fire, and should try to slow down the development of AGI[ASI] as much as possible, or at least steer towards worlds where it’s done only by extremely cautious and competent actors'' (Charbel-Raphaël, 2023). Recent statements of employees stepping down from AI developers express similar positions e.g. (Chughtai, 2026). 

\subsection{SCOPE}

Different AI failure vectors include inadequate training data sets causing \textit{misalignment} (including learnt bias, learnt ability to mislead, to be actively misdirected by malicious actor queries), \textit{sandbagging/exploration hacking}, hallucination, lack of observability (`\textit{interpretability}'), etc. and efforts to understand these is ongoing, in order to devise methods to overcome, control or mitigate them with technical assurance solutions and appropriate governance. These remain in the research stage, and are not the focus of this paper. Nor do we attempt to comment on their chances of future success\footnote{about which no consensus exists}, beyond the premise that AI and ASI in particular could cause major consequence failures i.e. that assurance cannot guarantee 100\% success at avoiding such failures, including those that threaten the existence of the human race. We also do not consider the balance of negative and positive risks. We assume that, if such truly catastrophic events occur, the prior benefits are moot; others have argued against this position by employing the `person affecting view (PAV)' (Narveson, 1967) (Bostrum 2026) - for a critique of the PAV, see Parfit (Parfit, 1976). We address a simple pragmatic observation: at the time of writing, developers such as Open AI, Google Deepmind, Meta, Anthropic and Hangzhou Deepseek remain engaged in a race to develop AGI/ASI without a clear public consensus on what to do about the current scientific inability to assure against AI threats. This raises questions about the forces guiding society's reaction to this situation and suggests that it is important to understand how a range of actors' motivations and incentives act on efforts to develop new AI RMG, and on willingness to constrain AGI/ASI development whilst safety solutions remain out of reach. It surfaces the question addressed by this paper: \textit{how to understand whether human society has the awareness, will and organisational structures/instruments to delay AGI/ASI (and AI in critical applications) developments until AI assurance science becomes available to control it effectively.}  

Our previous research studied how socio-technical factors in RMG proved important in disaster events in other industry sectors (Taylor, Van, May, Carhart, 2015)(Taylor, May, Weyman, Carhart, 2017) (Energy Institute, 2023). Here we seek to do something similar, in particular, within the context of AGI/ASI safety to identify how socio-technical factors determine the `field strength' or `climate' for AI analogues of the RMG pitfalls which have occurred in other sectors. This requires us to go beyond simple observations - e.g. ``focus on profit alone undermines safety'', ``innovation is a key part of national growth'', ``development and assurance complete for budget'', etc. - to build a picture of how a large number of these factors interact to determine the overall climate of risk.

\section{ARGUMENTATION USING CAUSAL LOOP DIAGRAMS}

\subsection{SOCIETAL CONTROL OF AI RISKS}

The adequacy of society's RMG response to threats is influenced by diverse motivations/incentives within societal `instruments' (such as commercial organisations, governments, regulators, researchers, the general public). These cannot be studied in isolation from each other; their overall effect is determined by their sometimes complex relationships to each other. Some are in a degree of conflict, such as a desire for freedom to innovate vs restrictions on development aimed at reducing risks. Are we willing to spend large resources on AI assurance, commensurate with that spent on development, and which does not provide immediate direct commercial advantage to AI developers or nations, and so delay reaping some of AIs undoubted benefits until we are sure we are in control? Different actors may take different positions and will have differing degrees of influence on outcomes. 

Socio-technical factors are particularly influential when science-based safety assurance is unclear i.e. the situation we find ourselves in currently with respect to AI safety. Pure technical assurance solutions to systematic AI failure would be great if we could eventually find them, but what should society do until then? Or what if the solutions exist and could be developed given time, but are expensive and no organisation has sufficient influence, resources or motivation to ensure they are fully and effectively implemented? What if there are stakeholders actively arguing against a full consideration of the risks, for example, where the potential for rapid commercial gain is extremely high or through fear of competitors getting there first? Is it necessary to take action to avoid a `race to the bottom' safety archetype (Acaroglu et al, 2017), in which companies and governments prioritise competitive development at the expense of adequate risk control and, if so, what actions would be effective? 

The answers to the above questions are not straightforward since the complexities and deep uncertainties surrounding AI risks and the effectiveness of RMG methods are a significant barrier to understanding. Given the uncertainty, organisations (companies and - it is recognised that a techno-centric view of the world has a profound political component (Ashcroft, 2023) - also governments), experiencing AI successes may be tempted to ``kick the [risk] problem into the long grass'' (Laibson, 1997) (Ainslie, 1975). A company's survival instinct is immediate and compelling; when a company fails this has rapid consequences - people lose money/investment/jobs. In contrast, large consequence or existential risks may appear unproven or `unreal' (not close to experience) because they have not yet happened. A threat's likelihood and its level of consequence, should it eventualise, are commonly understood components of the associated risk. We have argued in section \ref{section 1} that there are major uncertainties in the understanding of both. Furthermore, in the early stages of risk identification for any systems, the extent to which causes of, and paths to, threat eventualisation are understood could be called \textit{foreseeability}. It forms the basis for evaluation of both likelihood and consequences whether actuarial data is present or not (as is invariably the case for AI failures). Where threats and their paths to materialise are unforeseen, it is not possible to make efforts to study them further, which limits the breadth of risks recognised by society. 

It is necessary to take a perspective in which technology is a cog in a wider system. Further, it is not enough to identify societal instruments and their roles; it is necessary to articulate the factors underlying their mechanisms of influence (Berners-Lee, 2025), and the ways in which these interact across instruments in order to understand how everything works as a system. To understand these factors and therefore gain insights into how societal instruments can control AI risk is a Systems Thinking problem (Daniel Kim, 1999). Its complexity is one reason why the converse (i.e. how our societal instruments may be complicit in allowing AI systems to drift towards states of increasing and potentially unacceptable levels of risk), may be considered a realistic possibility. To guard against such a drift, it is necessary to understand the causative mechanisms using modelling to unpack the complexity, as far as possible, and expose the issues to decision-making and decision-influencing audiences. It is necessary to enhance our ability as a society to watch for those drivers e.g. to understand why `safewashing' occurs (Ren et al, 2024), in a formalism which promotes clarity, avoids ambiguity, makes it easier to subject the explanation to scrutiny, and helps to identify mitigations. Understanding the detail of how the various influences work together will make it possible to identify where and how to most efficiently put in place interventions/guards against the drivers undermining effective RMG. 

To investigate this question further, we place the dynamics of evolving interacting drivers of technological AI development within a risk framework, using detailed modelling of the arguments. 

\subsection{{MODELLING THE EFFECTIVENESS OF SOCIAL CONTROL OF AI RISKS}\label{the control}}

Traditionally, this type of argumentation is approached without the use of formal modelling. The arguments are reasoned, largely in natural language, leading to recommendations to avoid similar problems in future e.g. in a formal inquiry into the causes of a disaster (Moore-Brick et al., 2024). There is typically an emphasis on the clarity and arrangement of reasoning, written in bite-sized chunks, unavoidably separated from each other by the linear arrangement of written text, but also separated in the interests of achieving individuation of concepts. In one sense, this separation is unhelpful because it masks interactions between the separated chunks. In principle, it would be possible to attempt to use natural language to also capture these interactions and gain a systemic view. Such descriptions would be extremely difficult to write, convoluted, and hard to understand. 

Our premise is that a more formal, more concise and comprehensible modeling representation could help to provide a clearer picture of how diverse motivations and societal instruments interact i.e. work together as a whole. Parsimony is needed to keep the argumentation comprehensible i.e. it should be as simple as possible whilst describing what it needs to. To attempt to achieve this, we make the case for the use of Causal Loop Diagrams (CLDs) to capture arguments in a graphical notation.  Their value in depicting causal hypotheses and information utilisation has been advocated (Sterman, 2000), debated (Lane, 2008) and demonstrated (Van den Berg et al., 2025). The principles and benefits of `formalising' arguments by breaking them up into components and representing relationships between them graphically, have been established in safety analyses of large industrial plants [GSN (SCSC, 2026), and CAE (Adelard, 2026)]. The latter analyses do not use CLDs, and actors' motivations and incentives are not their focus. However, the different formalism of CLDs has been used to show how failures, or failure-incubating conditions, evolve dynamically in socio-technical systems (Leveson 2004) (Leveson 2011), including their use to identify the common systematic patterns that could lead to increased risk, and ensure that these patterns or archetypes are understood, so helping to ensure that attempts can be made to address the risks (Marais et al, 2006). They have been applied to perform risk and vulnerability analysis in sectors where careful safety argumentation involving socio-technical factors is key, such as the aerospace industry (e.g. Leveson et al, 2005), nuclear industry (e.g. Carhart and Yearworth, 2010, Salge and Milling, 2006), mining and increasingly in public health (e.g. Baugh-Littlejohns et al, 2018). The value of such diagrams to understanding and analysis have long been established both in general (Larkin, J.H. and Simon, H.A., 1987)  and specifically within argumentation (Van Gelder, T., 2003).

Causal Loop Diagrams emerge from Forrester's System Dynamics Modeling (Forrester, 1961, 1969, 1971). While System Dynamics is a quantitative simulation language, CLDs are more frequently used in a qualitative mode to explore and expose the qualitative dynamics of a system. CLDs are directed graphs, visually depicting causal influence between variables with arrows. They utilise two different types of arrow representing two different forms of causal influence. An arrow with a `+' or `s' at the head indicates that a change in a variable would cause a change in another dependent variable with the same sense of direction (i.e. an increase causes an increase and a decrease causes a decrease). An arrow with a `-' symbol or `o' at the head indicates that a change in a variable would cause a change in a dependent variable with the opposite sense of direction (i.e. an increase causes a decrease, and a decrease causes an increase). 

People have a tendency to focus on how an action/intervention affects a specific part, or aspect, of a system. Whilst their intent has a specific target, the consequences of their actions may in fact play out throughout, or at many locations in, the system. For example, corporate entities naturally focus on improved economics to survive and to increase profits/shareholder returns, but this may not always be to the best advantage of employees or society more generally (Crofts, 2025) (Laver, Runciman, 2024). CLDs are often used to facilitate the understanding of how `forces' work together in a system and therefore make it easier to map the wider consequences of what might first appear to be focused straightforward well intentioned actions. This role of CLDs is well documented (Marais, 2006) (Senge, 2006).  Parallels can be drawn by replacing the notion of `systems' with that of `arguments'. Whilst it may be reasonably easy to express individual parts of an argument in natural language, drawing out and exposing the interactions between these parts benefits from the CLD formalism. Our CLDs build arguments to explain the ways in which multiple different motivations interact, and the mechanisms by which motivations and the risks associated with threats interconnect. A key feature of CLDs for representation of argumentation is \textit{cyclicity} - the ability to model feedbacks - which is recognised as an important area for future safety research (Igarashi, Marais, 2025). 

\begin{figure}
    \centering
    \includegraphics[width=0.75\linewidth]{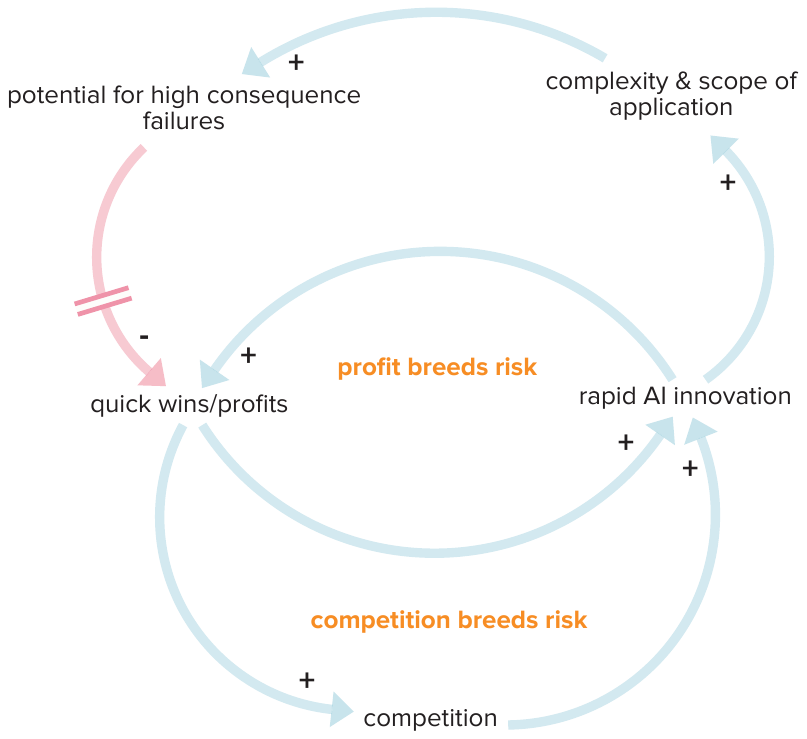}
    \caption{ Markets can undermine safety}
    \label{fig:unintended CLD}
\end{figure}

The CLD in Figure \ref{fig:unintended CLD} expresses the simple argument that markets can increase safety risks as an unintended consequence, in particular in the case of AI development. With it's reinforcing and balancing feedback loops acting in opposition, it offers parallels with arguably the most well-known system archetype, `Limits to Growth' (Senge, 1990). However, it elides most of the surrounding complexity, and this simplification is both useful in terms of abstraction and clarity, but also unhelpful when more detailed arguments are needed to identify interventions to control safety. 

\begin{figure}
    \centering
    \includegraphics[width=1\linewidth]{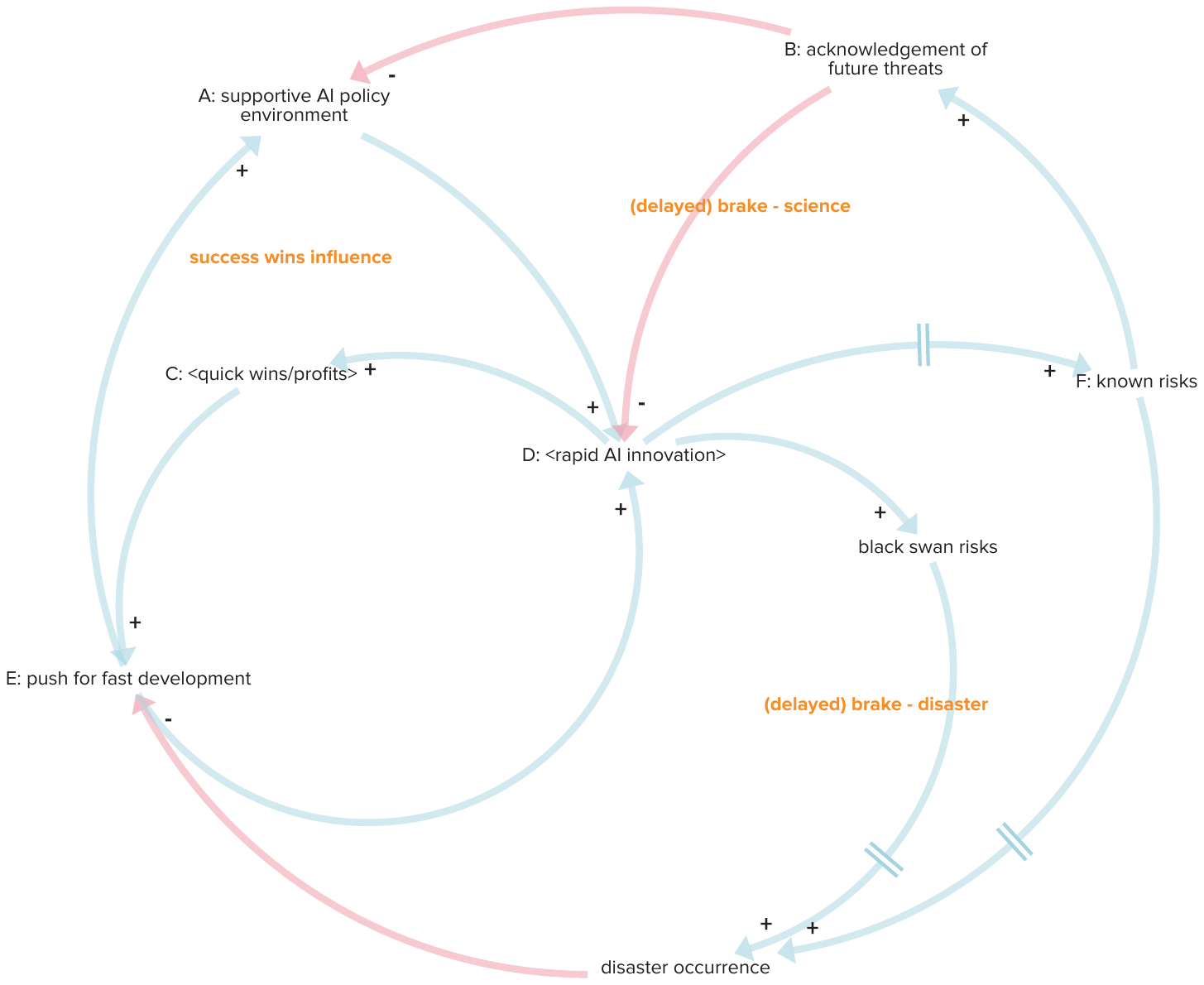}
    \caption{Tension between short term economic survival and safety}
    \label{fig:simple CLD}
\end{figure}

The CLD in Figure \ref{fig:simple CLD} adds more detail on control of AI developments, capturing the tension between an actors's immediate profit/survival instincts and the need to consider future threats, and the temporal mismatch between the two. The actor could be a company or a nation state - in which case, respectively, the wins are  survival/profits and national economic growth. This CLD captures, in a simple way, the increasing benefits/increasing threats nature of AI innovation. It shows two key reinforcing feedbacks driving an actor to rapid development of AI. Firstly, the drive for profit/survival D$\rightarrow$C$\rightarrow$E$\rightarrow$D. Secondly, feeding off these `wins', a desire to exert influence to create a supportive policy environment for AI development D$\rightarrow$C$\rightarrow$E$\rightarrow$A$\rightarrow$D. The drives to develop are mitigated by how well future threats are identified and how seriously they are considered in the actor's internal approach to development and in relevant external policy setting e.g. by government and independent regulators. The mitigations are present as two balancing loops D$\rightarrow$F$\rightarrow$B$\rightarrow$D  and D$\rightarrow$F$\rightarrow$B$\rightarrow$A$\rightarrow$D and also loops involving disaster occurrence, resulting in a CLD capturing arguments both promoting, and working to control, rapid AI development. 

\begin{figure}
    \centering   
    \includegraphics[width=1\linewidth]{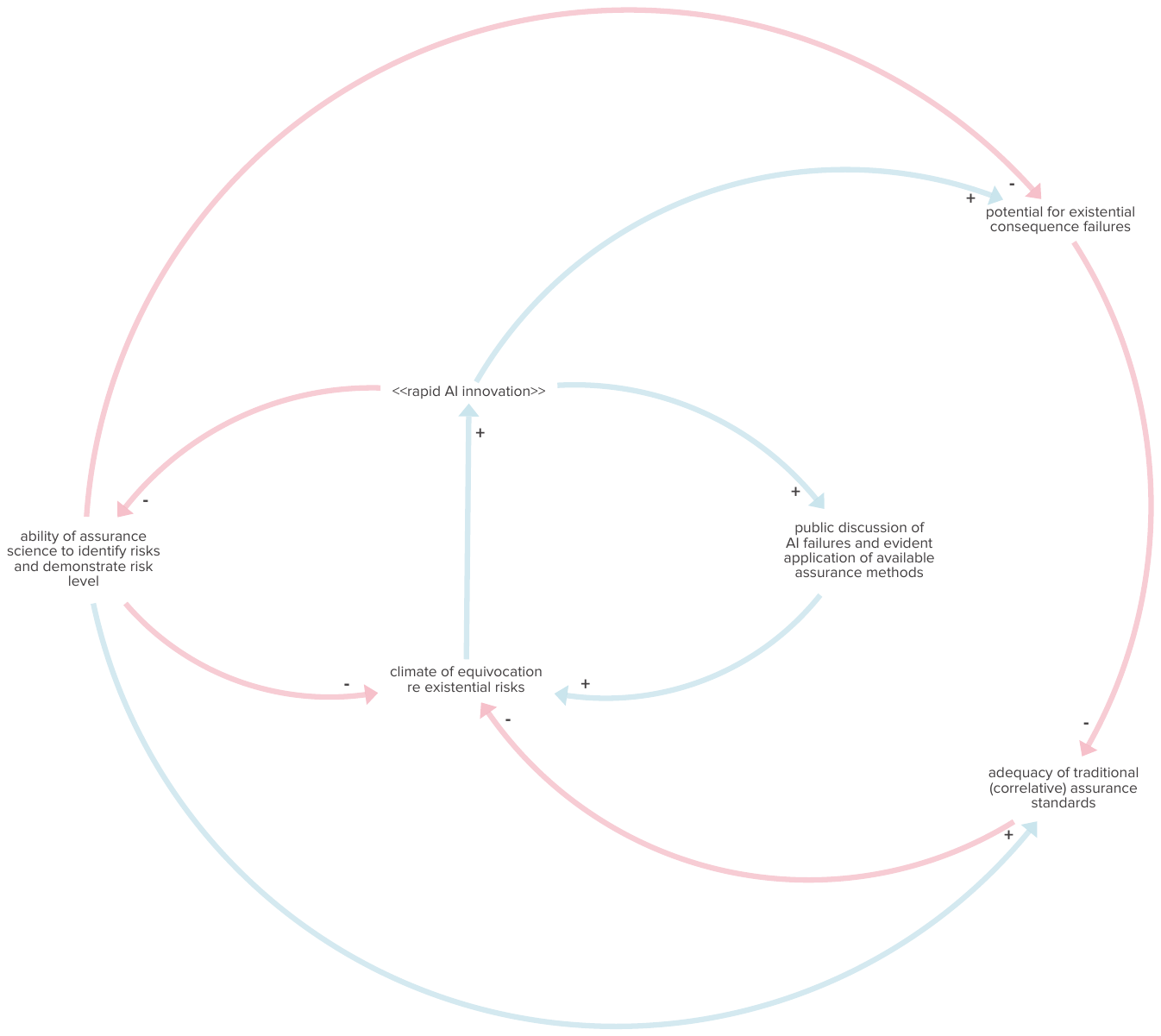}
    \caption{Assurance science and existential AI failures}
    \label{fig:equivocation CLD}
\end{figure}

\begin{figure}
    \centering
    \includegraphics[width=1\linewidth]{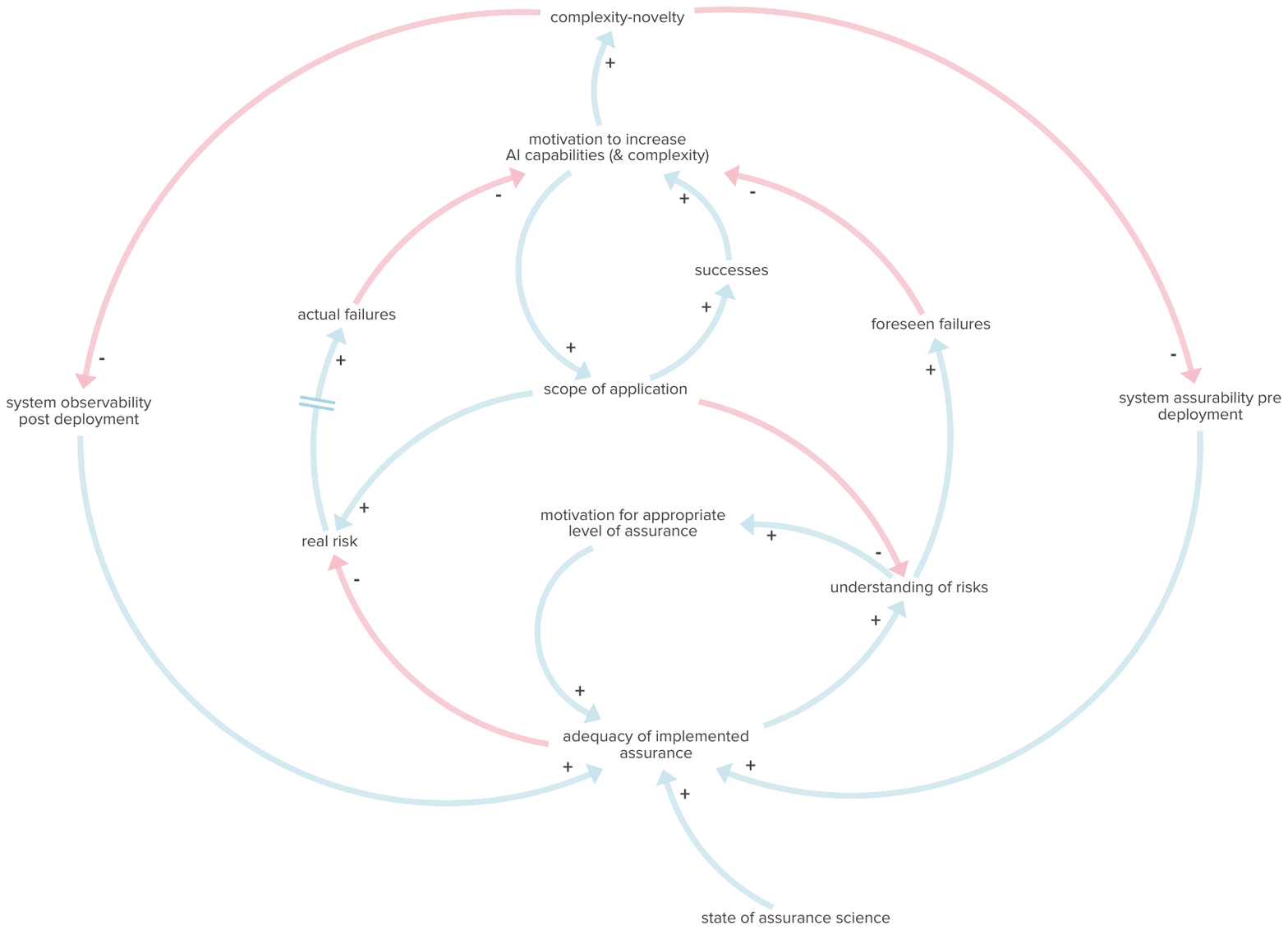}
    \caption{System complexity, capabilities and assurance}
    
    \label{fig:Increasing influence}
\end{figure}

Figure \ref{fig:equivocation CLD} uses a CLD to articulate a different aspect of the link between rapid innovation (hence increased capabilities/complexity) and the potential for high, potentially existential, failure. This CLD explores \footnote{In terms of AI safety, this reasoning is valid whilst existential threats remain potential rather than real. Unlike most risks, existential risks have not materialised previously and, if they did, there may be little or no scope to learn from experience.} how the state of assurance science is a key influence on the recognition of the need for restraints/safeguards. It argues that, as the potential for high consequence failures increases, our typically employed assurance methods become increasingly inadequate. Then that the same inadequacy is the source of the current high uncertainty around risks, which leaves room for equivocation.  The CLD features three balancing feedback loops that act to curtail motivation to increase AI capability in the face of inadequate assurance, countering any false comfort that may come from a lack of evidence of failure. However, there is also a reinforcing feedback loop on the right side of the diagram, whereby inadequate assurance methods hinder our ability to foresee failures. Issues can arise when this becomes dominant.  The absence of evidence of failure being taken as evidence of safety, or the acceptance of unexpected deviation because it does not have catastrophic consequences, has long been an area of concern in the safety sciences (e.g. Perrow, 1984, Vaughan, 1996, Rasmussen, 1997, Hollnagel, 2014)

It is already evident that these CLDs, whilst drawn separately, are not independent of each other: commercial incentives (Figure \ref{fig:unintended CLD})  increase the attraction of equivocation for companies and governments, as do the non-commercial benefits of AI e.g. in health.  

Discussion in the media around AI safety, in particular where initiated by AI developers, is a double edged sword. This appears to surface concerns whilst, on the other, gives the public the impression that `everything is in hand'. The notion that assurance best practice will be applied, and production of academic documents on the bases for future AI safety standards (Clymer et al, 2024), act to boost public confidence where confidence is not necessarily warranted. These factors work to allow equivocation on the risks and unabated development towards AGI/ASI. In fact, as seen in section \ref{section 1}, there are many reasons to assume that things can go wrong. Suppose we assume, for consequential AI systems, we are able to reach a position where our testing/assurance `sees no evil'. There are two possible explanations for this: the most easily expressed is that the systems are safe, but a second possible reason is that our assurance tools are insufficiently powerfully to surface failures. The second reason is harder to explain, and more difficult for people to agree with unless they have deep technical knowledge of assurance science and its limitations. 

When failure consequences are extreme, adequate management of risk requires high confidence that failure occurrence probabilities are extremely low. Given the complexity of AI systems, high confidence would only be possible when low failure probabilities are demonstrated using scientifically defensible methods of assurance, and such methods are profoundly lacking. Nearly all assurance methods\footnote{including formal proof methods, unless they achieve 100 percent correctness, since they say nothing about the frequency of any remaining failures e.g. failure probability depends on usage profiles which are outside the scope of formal proof methods} are `correlative' in the sense that careful development methods for construction, testing and control are used, and these could be `expected' to result in lower failure probabilities. This is the basis of assurance against systematic failure in international safety standards for existing critical systems. However, this approach does not estimate probability in a scientific or statistical sense and is best described as engineering judgment, which is insufficient for arguing AGI/ASI safety where system complexity and stakes are extreme. Figure \ref{fig:equivocation CLD}  therefore articulates an argument that, as we give AI systems increased capabilities and responsibilities and the consequences of failures become more extreme (in the limit existential), the idea that application of current best assurance practices is sufficient to justify unabated AI development becomes progressively more unconvincing and in the limit absurd. 

Expanding on the arguments around how increasing system complexity and capabilities interact with assurance, Figure \ref{fig:Increasing influence} separates \textit{system observability post deployment} and \textit{system assurability pre deployment} as system features directly influencing \textit{adequacy of assurance}, alongside the \textit{state of assurance science} and the thoroughness in applying it; the latter represented as \textit{motivation for appropriate level of assurance}. The gap separating real risks and what is understood about risks is important in that the assurance processes can in principle act as a brake on increasing system complexity and capabilities, but this can only occur based on what is understood about risks, rather than the actual risk level. Inevitably, this means a lack of knowledge of risks, in terms of either failure consequences or frequency, can result in inadequate `braking' (on AI development) in practise. 

Figure \ref{fig:Increasing influence} applies in a context where progressive development of systems whose consequences of failure are large and increasing, but there are reasons why assurance of AI in particular poses new challenges. These include responsibilities which, in contrast to traditional engineered systems, are not determined by us; an ASI system may claim responsibilities for itself. It is currently unclear how to prevent ASI from developing a notion of value of its own existence, and it is plausible that the increased reasoning capabilities necessary for ASI will defeat current safety assurance methods. Furthermore, it is likely that the ASI becomes better at deception than humans. The result would be reduction in \textit{system observability} (and within that \textit{interpretability}) as the ASI acts to frustrate attempts to observe untoward ASI behaviours. Similarly, ASI may learn to recognise and circumvent guardrails imposed during construction and training, a new and potentially catastrophic undermining of \textit{system assurability}. These problems can only be addressed through new assurance science.  

\begin{figure}
    \centering
    \includegraphics[width=1\linewidth]{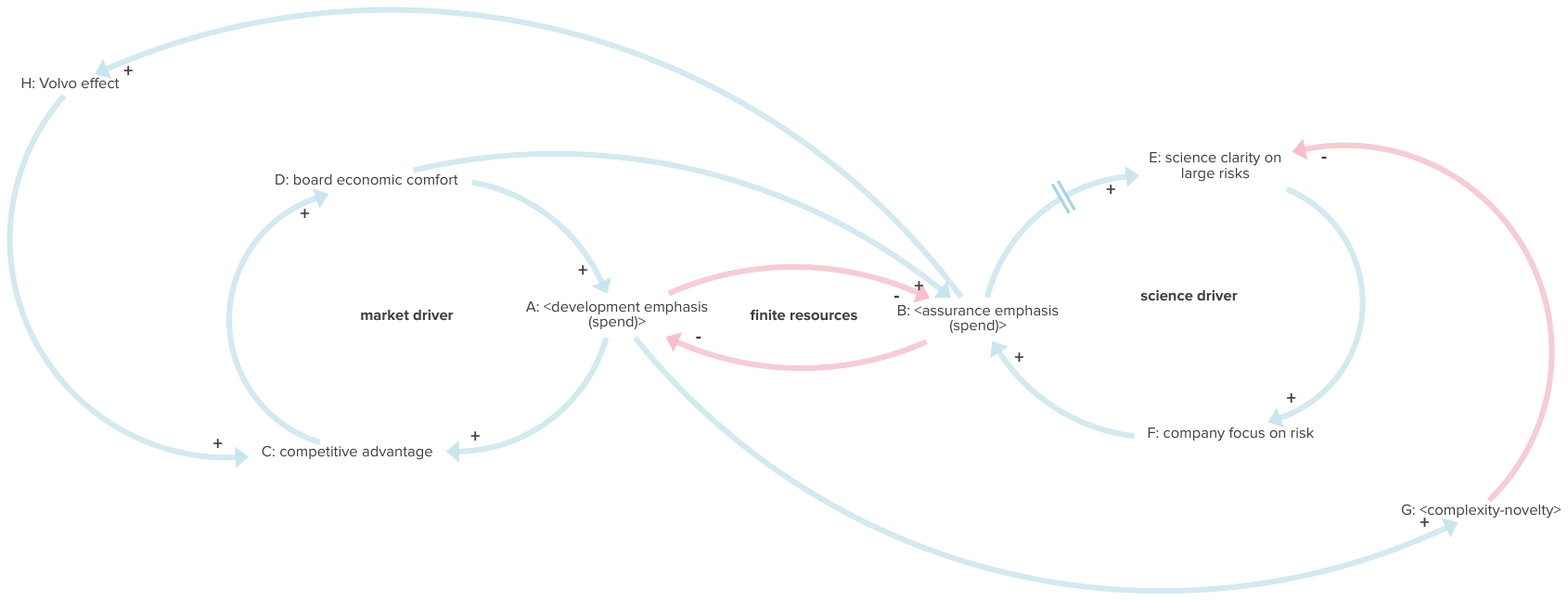}
    \caption{Development and Assurance Compete}
    \label{fig:extended CLD}
\end{figure}

Figure  \ref{fig:extended CLD} presents an argument structure regarding a company's different views of development and assurance processes, in the context of potentially existential risk AI, and where the assurance problem remains unsolved. The company's finite resources must be allocated between the two processes which are driven by their own reinforcement loops \textit{market driver} and \textit{science driver} respectively.  Both rely on company policy for support and they are in competition for resources. In addition, assurance emphasis (in particular dissemination of assurance successes) supports the market driver loop through the `Volvo effect' where customers appreciate safety. Development emphasis, however, tends to create complexity which undermines the science drive by making it harder to understand risks. The CLD again asserts that it is the level of risk understanding or belief that drives the assurance emphasis (rather than the actual risk level which is unknown). Also the delay notation does some heavy lifting here, representing the observation that advances in assurance appear, at least to date, to be more difficult than the advances in capabilities which have produced current AI systems. 

The consequence of accepting the arguments in Figure \ref{fig:extended CLD} is that improved science understanding can decrease the `comfort' of the companies Board and executives (path E$\rightarrow$F$\rightarrow$B$\rightarrow$A$\rightarrow$C$\rightarrow$D). A second route E$\rightarrow$F$\rightarrow$B$\rightarrow$H$\rightarrow$C$\rightarrow$D helps the Board. Similarly, in D$\rightarrow$A$\rightarrow$B$\rightarrow$E, reducing Board comfort supports scientific understanding, whilst D$\rightarrow$B$\rightarrow$E undermines it.\footnote{Figure \ref{fig:extended CLD} becomes invalid if the ASI safety assurance problem is solved by science. } 

\begin{sidewaysfigure}
    \centering
    \includegraphics[width=1\linewidth]{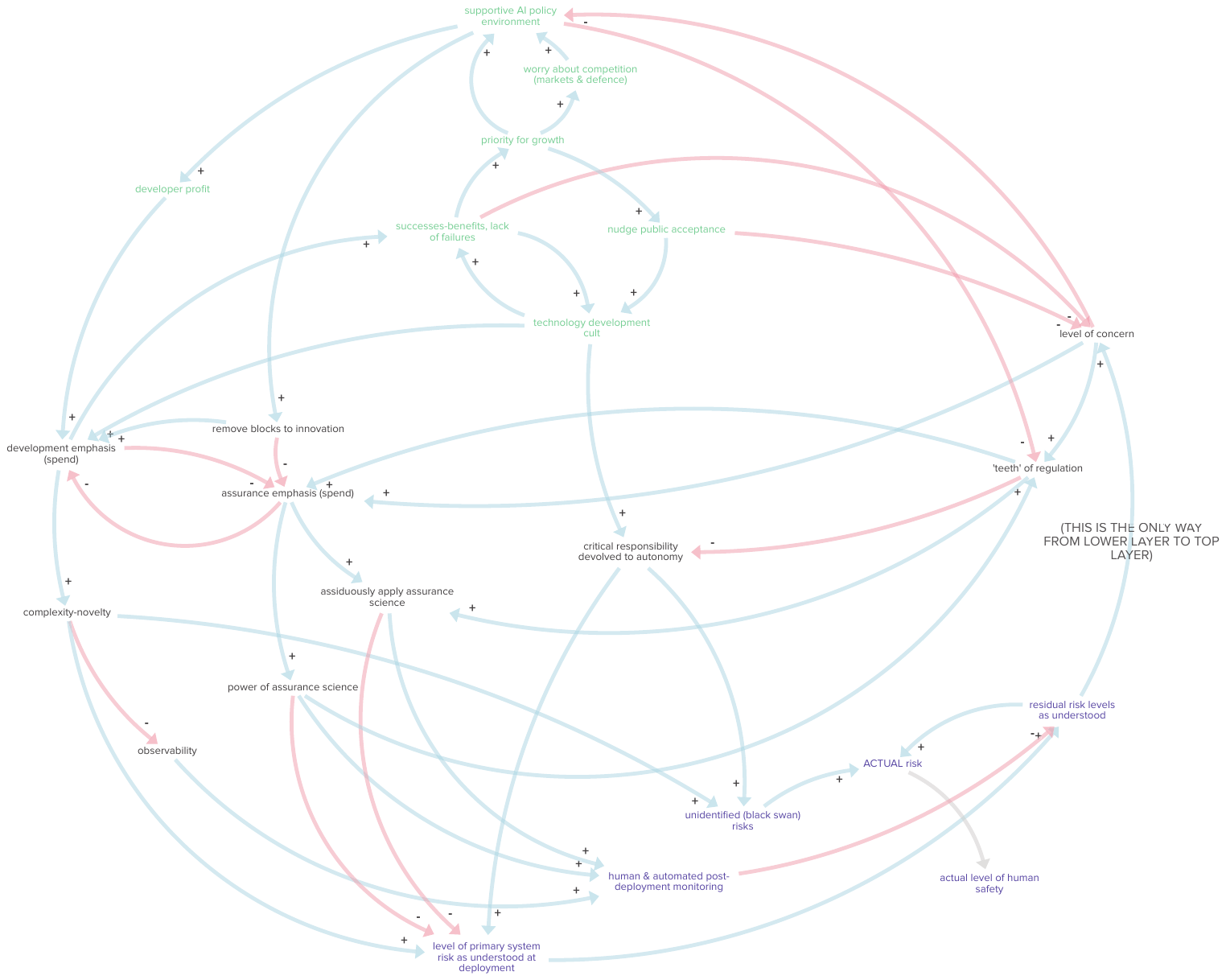}
    \caption{More detailed analysis of the impact of incentives and motivations in AI safety}
    \label{fig:complex CLD v3}
\end{sidewaysfigure}

These CLDs model bite-sized, separate arguments in isolation from each another. The shared nodes indicate that they are connected and to inform the answers to practical questions (such as 1-7 below), we investigate this more systemic level of argumentation. Figure \ref{fig:complex CLD v3} is an attempt to build such an argument. 
\begin{enumerate}
    \item Acknowledgment of risks is key for control of AI development - what societal instruments are relevant to this?   
    \item What is the role of public opinion regarding AI threats? And what drives acknowledgment and communication of these threats (vs the benefits of AI) to the public? 
    \item It seems important that methods of assuring AI systems (avoiding or at least mitigating the threats, identified or otherwise) are poorly understood currently. What are the various implications of this? 
    \item Where does the \textit{level} of threat influence the argument? Understanding the level of threat is central in the approach taken in current safety standards - is that approach applicable to AI threats? 
    \begin{itemize}
        \item the level of responsibility handed over to AI is important here - where all possible consequences of failure are small there is little reason to worry. 
    \end{itemize}
    \item What drivers influence governments in determining the policy environment? 
    \item What is the role of regulation and is it capable of controlling risks in the current policy landscape? 
    \item The previous CLDs articulate factors driving system complexity - what are the wider effects of this in the threat landscape? 
\end{enumerate}

\section{DISCUSSION OF Figure \ref{fig:complex CLD v3}}

\subsection{CLD CONSTRUCTION}\label{construction process}

The CLD (Figure \ref{fig:complex CLD v3}) places atomic observations from the literature in table 1 in Appendix A within a wider systemic argument. It was built mainly using a simple process of adding binary links (individual links between two neighbouring nodes) one-by-one incrementally. These relationships are explicitly inserted `as is' into the CLD, for example: 
\begin{itemize}
    \item overt government and company support for AI (Variable \textit{priority for growth}) nudges public acceptance (Variable \textit{nudge public acceptance})
\end{itemize}
    \begin{itemize}
        \item a government with a \textit{priority for growth} will \textit{worry about competition}, in turn providing a \textit{supportive AI policy environment} for further development of the technology
        \item an important feature of \textit{complexity} is that it influences the effectiveness of assurance in various ways: testing/proving the primary system is more difficult and it may make it harder to find effective risk reduction system `guardrails', both acting to increase risks, it can decrease \textit{observability}, and  increase the potential for unforeseen (Black Swan) risks. 
    \end{itemize}

The process of arriving at Figure \ref{fig:complex CLD v3} was highly iterative. Once reached, it was observed that the overall structure of the argument divides naturally into three layers or `regions' which were then highlighted in the CLD:\newline 
L1 (green nodes) - motivations/incentives\newline
L2 (black nodes) - actions\newline
L3 (purple nodes) - effects on risks. \newline

It is notable that the literature describes many influences from L1, through L2 and L3, but there is only one route by which L3 informs L2 (the effect of \textit{residual risk levels as understood} on the \textit{level of concern}), and this connects to the only route by which L2 influences L1 ( the effect of \textit{development emphasis (spend)} on \textit{sucesses-benefits, lack of failures}).

Some more intricate CLD structures - i.e. they appear as structures of the argument, rather than simple binary links - were also inserted directly during construction. For example, some simple familiar argument structures were inserted as simple loops e.g. concerning competition for resources, and endorsment of the development cult. In the latter, striking success stories reinforce an emphasis on technological advances (Brynjolfsson, 2014) and the advances in turn lead to further success stories. This has been discussed in various fields including risk management, organisational behaviour, and psychology [Reason, 1997] [Weick and Sutcliffe, 2007]. By itself, the loop appears positive, but the purpose of the CLD is to place it within a wider context where, in this case, the effect is to increase risks.  

A superficial reading of the CLD is that it simply captures arguments to describe the forces driving AI innovation, but a key feature is that it also relates these forces to risk levels. The CLD identifies many factors directly influencing the risk levels: \textit{power of assurance science}, \textit{complexity-novelty}, \textit{observability}, the degree to which the science is applied (\textit{assiduously apply science}), and \textit{critical responsibility devolved to autonomy}. A key aspect of the risk is that its level is unknown. One form of incompleteness in assurance is captured in terms of black swan risks. A second form arises since, even when a risk has been identified, this does not mean that the level of risk is understood (this latter form is implicit i.e. it is not modelled directly in the CLD). The real level of risk of major failures and the level of risk that is understood about such events are different entities, the gap mediated by the effectiveness of assurance. A higher magnitude of understood risk will have a balancing effect on public amenability to AI technology, provided it is communicated (Sharma, 2024) - see also wider related discussions (Reason, 1997), (Leveson, 2011), (Dekker, 2011), (Perrow, 1984), (Hollnagel, 2014), \& (Taleb, 2007). On the other hand, nudges towards positive public opinion (including risk tropes such as ‘there has always been fear of new technology’, ‘its turned out okay so far’, ‘regulation stifles innovation’) result in greater public amenability to AI deployment (Sunstein, 2014), (Rotolo et al, 2015), \& (Cohen, 2009).

\subsection{EXAMPLES OF FINDINGS (ARGUMENTS) WHICH EMERGE FROM ANALYSIS OF THE CLD }

The CLD contruction process in section \ref{construction process} collates various forms of reasoning about AI risks, but the power of CLDs is that other ideas emerge as messages from the CLD after it has been constructed. 
 
\begin{figure}
    \centering
    \includegraphics[width=0.5\linewidth]{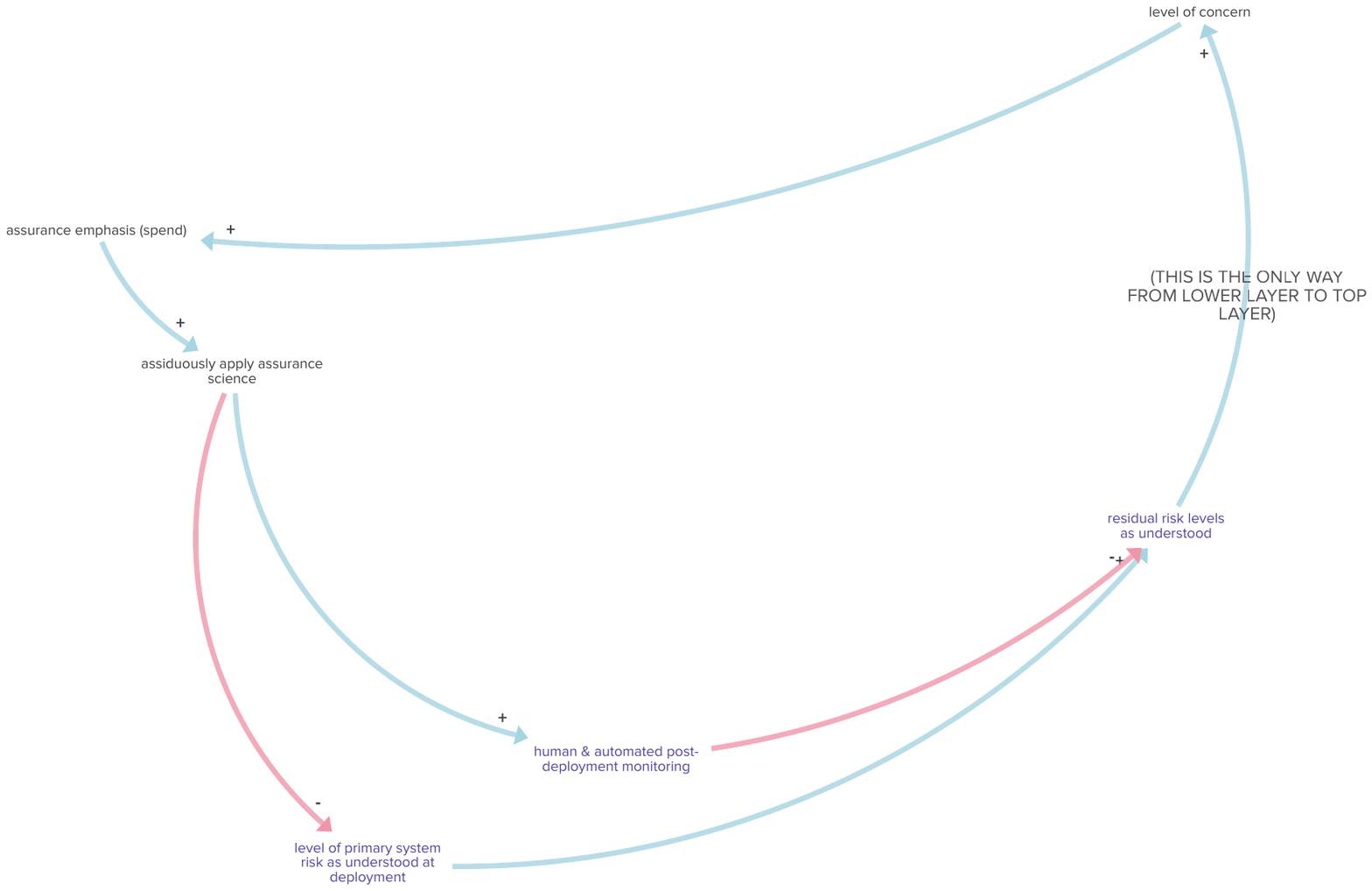}
    \caption{Knowledge of risks controls assurance effort}
    \label{fig:risk controls assurance}
\end{figure}

Some familiar arguments were not inserted intentionally but as arise as subnets. For example, multi-loop \textit{knowledge of risks controls assurance effort} (Figure \ref{fig:risk controls assurance}) captures the principle that higher risks warrant more effort to reduce them, consistent with international safety standards.  

The process also results in less familiar and more detailed cases. For example, Figure \ref{fig:complex CLD v3}  identifies many reasons why inadequate RMG is a real concern and, in doing so, also identifies leverage points which can be exploited to achieve more effective governance. Figure \ref{fig:extended CLD} argues that AI stakeholders, both commercial and governmental, are incentivised to proceed with AI developments as rapidly as possible. Figure \ref{fig:complex CLD v3} includes these ideas but puts them in a wider context, positing multiple processes mutually reinforcing each other to promote AI development, but also processes concerning assurance science which could in future provide a counterbalance powerful enough to prevent dangerous AI development. The latter offers some reason for confidence in principle, but the CLD goes beyond that to argue that whether it plays out this way depends crucially on the incentives and motivations of the stakeholders. In other words, bringing together disparate arguments in a visually structured way reveals reinforcing feedback mechanisms driving innovation and also balancing control and governance. The relative effectiveness, efficiency and strength of these will dictate whether safety governance co-evolves or lags innovation.  

Regarding the top level structure of Figure \ref{fig:complex CLD v3}, the connections between levels show a natural flow of causal influence L1$\rightarrow$L2$\rightarrow$L3 but there are two noticeable exceptions: \textit{development spend} (L2) feeds back to \textit{successes-benefits} (L1); and L3$\rightarrow$L1 occurs through what is known about risks (\textit{residual known risks}) feeding back to \textit{level of concern}. That \textit{level of concern} is crucial to decisions regarding the safety of AI applications at a policy level is not surprising, but it is problematic because the complexity of the arguments in Figure \ref{fig:complex CLD v3} creates uncertainty and ambiguity in understanding and articulation of risk levels, in addition to the inherent unavoidable uncertainty which becomes apparent when the arguments are carefully articulated in a CLD. 

One of the most striking features of the CLD in Figure \ref{fig:complex CLD v3} is the number of  reinforcing feedback loops driving belief in AI technologies, acting as `pressures' underlying rapid growth in AI developments. If these were minor variations of a single phenomenon, this would be less remarkable, but the arguments are diverse. Beyond simple loops such as 

\textit{successes-benefits, lack of failures} $\rightarrow$  \textit{technology development cult} $\rightarrow$ \textit{successes-benefits, lack of failures}

other feedback paths are more convoluted, for example increasing system complexity undermines the capability of assurance science, in turn decreasing our understanding and awareness of risk and increasing policies to promote tech development, and there are additional paths to undesirable effects emanating from tech cult system development e.g. enthusiastic hand over of more responsibility to systems, international market pressures, a need for growth which will call for Government and commercial organisations to support innovation and/or remove blocks to innovation (Porter, 1990), all acting to increase risk levels. On its own, the greater number of reinforcing loops supporting development does not demonstrate that development pressures are stronger than safety controls. CLDs do not specify which effects are strongest - see section \ref{further work}. However, the fact that the loops are diverse and highly plausible - and in notable contrast with those supporting safety which rely on assurance science and regulation both of which are currently weak (see section \ref{section 1}) and are contained in loops which undermine them - depicts cause for concern. 

Notwithstanding the benefits of competitive markets, in this context the CLD argues that they contain significant pitfalls in the context of ASI developments \footnote{again, we are assuming that failures can cause major threats}. The drive for innovation spurs competition dynamics on national and global scales leading to increased market pressure to develop more systems, more complex systems, and quicker, more extensive use of them. Commercial \& societal benefits, and intense competition, are incentives for companies to prioritise short term market survival and profit over safety, in particular, to prioritise more complex and powerful AI, rather than the safest AI, especially whilst the potential threats remain unrealised. History demonstrates our ability as a society to actively ignore, or elide, known but uncertain longer-term risk outcomes: examples include smoking, climate change, and the disasters at Grenfell Towers and Fukushima. ASI presents uncertain threats with much greater potential consequences (Hendrycks, Mazeika, Woodside 2023) (and as discussed in section \ref{section 1}). 

The CLD articulates a crucial feedback: development of assurance science relies on the strength of motivations to achieve safety, but these motivations themselves are critically dependent on identifying and understanding the level of risks through assurance science (\textit{power of assurance science}). One corollary of this arises because, as discussed in section \ref{section 1}, this science is currently weak, and therefore the safety-promoting feedback from the actions (L2) and risks (L3) levels to motivations (L1), via \textit{residual known risk}, is weak. Rapid development of assurance science is therefore required for AI safety, yet the CLD proposes reasons why \textit{development emphasis} competes with and is favored over \textit{assurance emphasis} in reinforcing loop \textit{competition for resources}

\textit{development emphasis (spend)} $\rightarrow$ \textit{assurance emphasis (spend)} $\rightarrow$ \textit{development emphasis (spend)}

\begin{figure}
    \centering
    \includegraphics[width=0.5\linewidth]{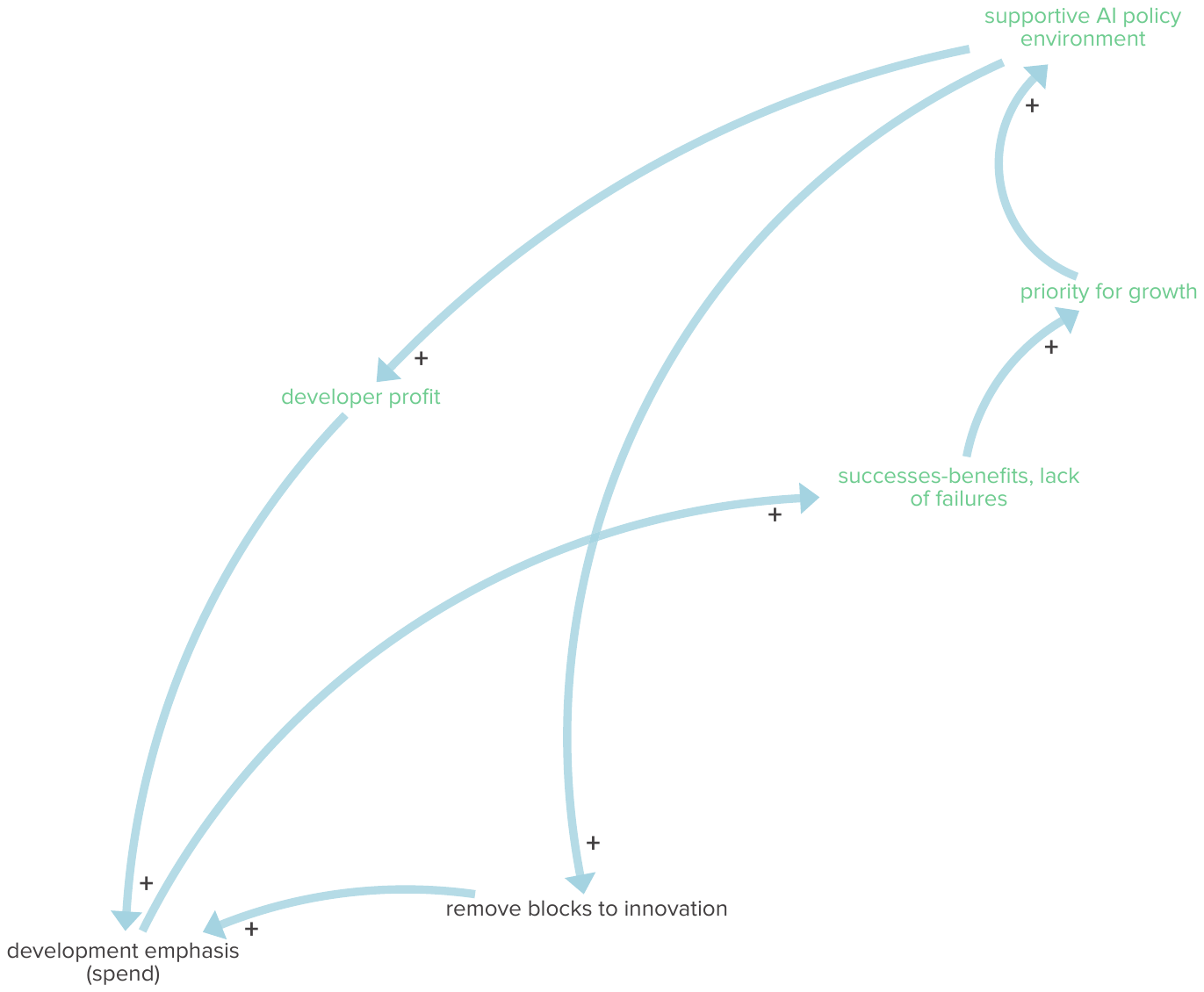}
    \caption{Spiraling development spend}
    \label{fig:spiraling}
\end{figure}

\begin{figure}
    \centering
    \includegraphics[width=0.5\linewidth]{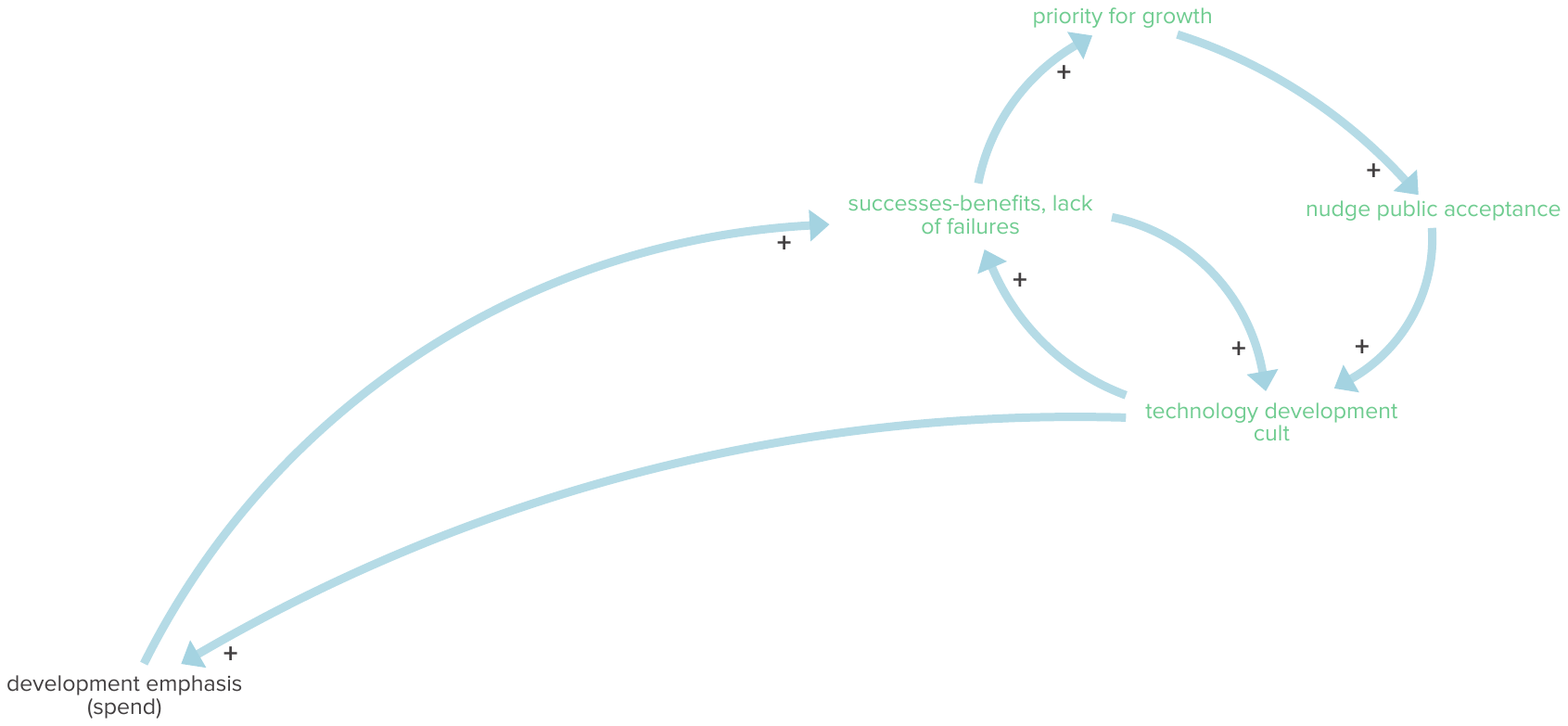}
    \caption{Endorsing development cult}
    \label{fig:devcult}
\end{figure}

Double reinforcement loops \textit{spiraling development spend} (Figure \ref{fig:spiraling}) and \textit{endorsing development cult} (Figure \ref{fig:devcult}) give examples of the forces promoting development (\textit{development emphasis}), in contrast to, and directly undermining (through reinforcing loop \textit{competition for resources}), \textit{assurance emphasis}.   

\textit{Level of concern} and \textit{teeth of regulator} in principle provide support for assurance but the CLD also includes strong influences suppressing these. For example, when assurance science leaves room for uncertainty, innovation can become a mantra which trumps everything else, and support for assurance science and for regulation is undermined. 

Assurance science and \textit{residual known risk} have a similar key role in providing evidence to regulators. In particular, their influence on key factors with the potential to improve safety, namely, \textit{assurance emphasis (spend)} and the level of \textit{critical responsibility handed to autonomy}. These are key processes since other actors are not naturally predisposed to perform the regulator's role, and regulation may be influenced strongly by government (see \textit{supportive AI policy environment}) where there is the potential for the required technical understanding/focus to be overwhelmed by other more traditional focuses such as supporting national wealth in international competitive markets. 

Within the motivation layer (L1), \textit{level of concern} is the key factor acting to promote safety, which highlights the importance of the forces working against this in the form of  enthusiastic governments supportive of AI development and weak assurance science underemphasizing \textit{residual known risks}. 

Loops 
\textit{develop assurance science I (testing) }

\textit{level of concern} $\rightarrow$ \textit{(assurance emphasis (spend)} $||$ \textit{teeth of regulation} $\rightarrow$ \textit{assurance emphasis (spend) )} $\rightarrow$ \textit{power of assurance science} $\rightarrow$ \textit{understanding of primary system risk levels} $\rightarrow$ \textit{residual understood risk levels} $\rightarrow$ \textit{level of concern}

\textit{and develop assurance science II (safeguards) }

\begin{figure}
    \centering
    \includegraphics[width=0.5\linewidth]{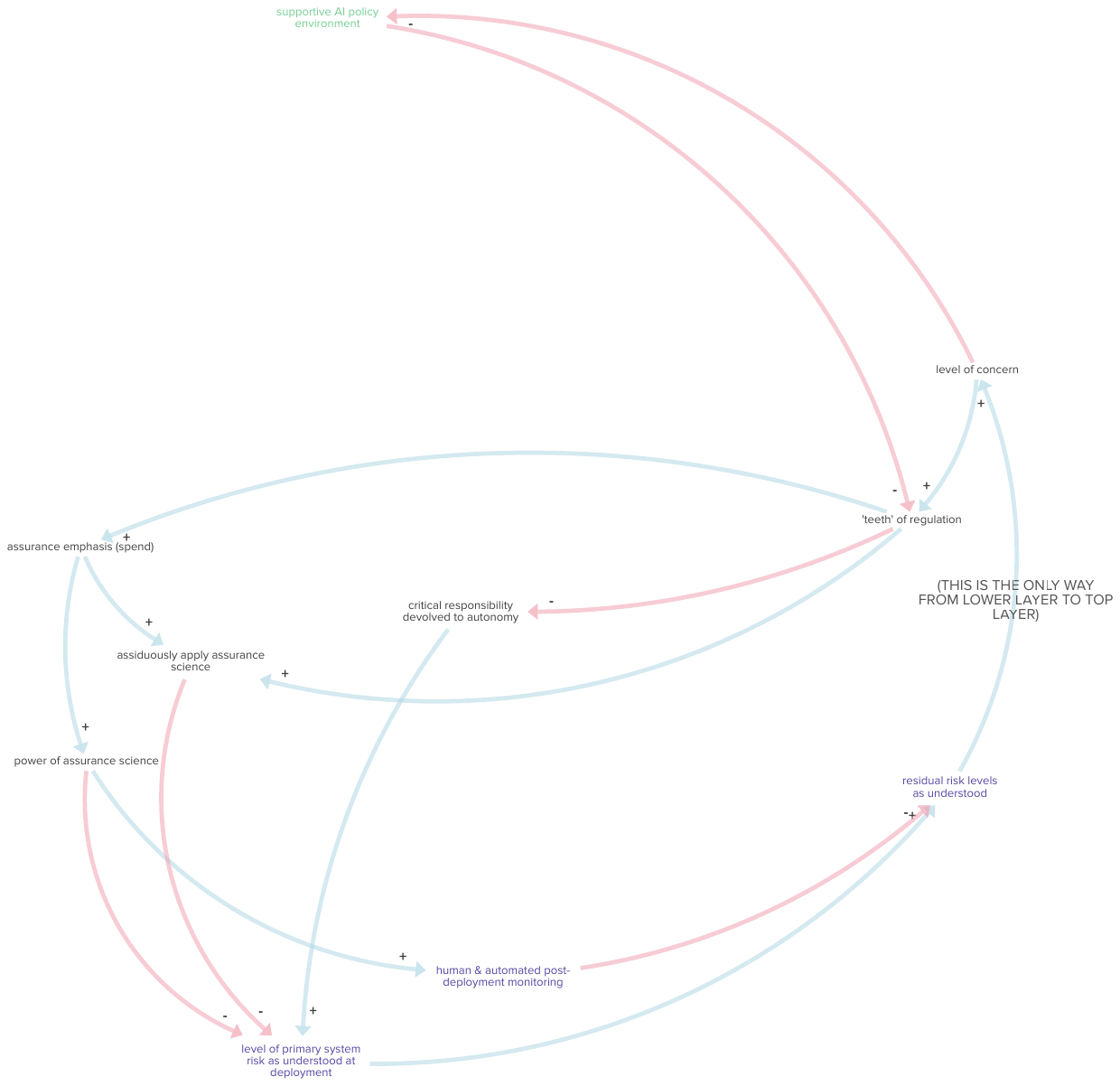}
    \caption{Subnet `power of regulator depends on known risks'}
    \label{fig:regulator power}
\end{figure}

\textit{level of concern} $\rightarrow$ \textit{(assurance emphasis (spend)} $||$ \textit{teeth of regulation} $\rightarrow$ \textit{assurance emphasis (spend) )} $\rightarrow$ \textit{power of assurance science} $\rightarrow$ \textit{human and automated monitoring} $\rightarrow$ \textit{residual understood risk levels} $\rightarrow$ \textit{level of concern}

capture the links between motivations and the state of assurance science:  better understanding of risk informs \textit{level of concern} which has multiple influences in L1 and L2. A pattern emerges illuminating the ubiquitous role of \textit{level of concern}. Subnet \textit{power of regulator depends on known risks} (Figure  \ref{fig:regulator power}) articulates how the various influences of regulation on safety are dependent on what is known about the risks (and hence \textit{level of concern}), and also displays the \textit{assurance science-regulator symbiosis} which exists (the regulator uses and encourages assurance science advancements, and such advancements provides the regulator with increased regulatory power). 

\section{CONCLUSIONS}   

System assurance becomes more important as we build systems with greater potential to cause harm. Unfortunately, AI systems, and software more generally, can be built before scientific assurance methods are available to provide adequate safety. New capabilities are often achieved using additional system complexity and size, creating new types of systematic failure which can not be managed through existing assurance science. For this reason, given the rapid progress and expansion in use of AI, a reasonable case can be made that ASI assurance is one of the most pressing open problems in science. 

We have started from the premise that failures of future AI systems with either high capabilities (AGI/ASI) or high responsibilities (e.g. in decisions on deployment of nuclear missiles) can pose major threats to society. Growing AI capabilities and, in particular, future ASI capabilities, will mean that we can ask these systems to do more for us. Furthermore, it is commercially attractive to make us more reliant on AI. So failures become more consequential. AI is part of a wider trend in which the consequences of man-made system failures are increasing rapidly and there is a growing mismatch between our reliance on these systems and our ability to make them safe. The potential for AGI/ASI systems to fail to act according to human wishes, or even to act to satisfy malign human wishes, raise the possibility of some worst case (even existential) consequences to dwarf that of previous high hazard technologies. Large uncertainties exist around both the probabilities and consequences of these possibilities yet decisions on how to proceed with ASI development need to be made now. 

In section \ref{section 1} we have argued that, an effective response to high-uncertainty extreme-consequence failures requires new assurance capabilities, a fact which sits alongside enticing commercial and national defence goals, making for uncomfortable discussions surrounding the inadequacy of RMG for current AI and, in particular, future ASI. We have approached this conundrum as a systems thinking problem to articulate labyrinthine arguments linking motivations/incentives with risk. Argument structures were created to describe the factors driving society's response to the threats using Causal Loop Diagram (CLD) graphical modelling. Existing observations from the literature form some of the atomic links in the structures and this is a limited form of validation but, more interestingly, this demonstrates the inadequacy of the observations in isolation i.e. that to understand their implications it is necessary to study their systemic context. The arguments describe the processes driving AI capabilities development and enabling and blocking effective AI RMG, and describe how these operate within a risk context. 

One conclusion is that CLDs can articulate detailed argumentation illustrating how the actors' motivations/incentives and AI risk outcomes are related via multiple mutually interacting feedback loops. CLDs use a parsimonious formalism which provides a powerful complement to natural language where the latter on its own would be lengthy, convoluted and hard-to-follow. CLDs also benefit from a small notation set. This means there is little overhead involved in learning how to read and construct them, making them a convenient medium for dissemination and for collaborative modelling of complex arguments spanning multiple disciplines.\footnote{To be able to intervene effectively, policy actors in this space need to be across the operation of feedbacks which does involve a level of complexity apparent in the CLDs, but one which may be unavoidable.}  Figures \ref{fig:unintended CLD} to \ref{fig:complex CLD v3} do not provide a complete picture of the factors surrounding society's approach to AI risks, but are a starting point for ongoing refinement of the arguments. The articulation they offer is a tool to help inform policy on issues such as research spend, AI development constraints matched to the state of scientific assurance, the need for international agreements on AI development, the extent to which the private sector is given a free hand in AI technology in a market economy, and roles for independent non-commercial regulatory entities.   

Government initiatives, and drive from commercial organisations to support innovation can create significant pressure to relax technological regulation, and less Government or commercial support for assurance research funding (Edler et al, 2017) (Stiglitz, 2016). Even independent regulators are subject to informal government influences, and there are also direct means of influence e.g. vested commercial interests having a strong presence in safety standards bodies. Figure \ref{fig:complex CLD v3} therefore lays out compelling reasons to strongly protect assurance \& regulatory processes from `pure market' forces. The CLDs give clear reasons why markets and commercial organisations should not be given sole responsibility to decide on the level of effort to control AI risks. In addition, figures \ref{fig:unintended CLD} to \ref{fig:complex CLD v3} make explicit the reasons why commercial organisations, but also governments, are incentivised to focus mainly on development goals, and may seek to align the public with that viewpoint.  There may be no such thing as a pure market economy (Chang, 2010) but the CLDs provide a plausible explanation for how, unchecked, features that economies contain naturally - such as competition and the drive to prioritise rapid innovation over careful progress - could incubate disaster when large profits are accompanied by uncertain existential threats.  

The CLDs (most clearly in Figure \ref{fig:equivocation CLD}) identify a crucial role played by uncertainty in arguments attempting to address the research question surfaced at the end of section \ref{section 1}. Some AI risks may be well understood. Others will not even have been recognised. Yet other risks will be identified but of unknown magnitude. The nature of the threats is `in principle' rather than observed or demonstrated: given current assurance methods, a safety-critical AI system can not be assured to be sufficiently safe but, conversely, prior to real use and assuming it undergoes careful development methods and passes the tests it is subjected to, it is not demonstrated to be unsafe either. It is, for example, possible to make the claim ``scientific evidence demonstrating high risk from carefully constructed and assured AI is lacking''. The CLDs suggest that, in practice, this uncertainty in assurance science leaves room for equivocation and scope for other motivations to overwhelm appropriate caution. Therefore, the fact that assurance of complex systems, and of ASI in particular, is fundamentally incomplete has serious implications. It can perplex policy makers, and weakens developers' legal responsibilities to implement assurance; since science does not provide the tools to achieve high confidence in systems - or even a sound understanding of the link between assurance methods and the confidence they demonstrate - it is unclear what position they must adopt. Figure \ref{fig:complex CLD v3} suggests that actors may use this to equivocate and therefore profit in competitive hawkish environments which brand cautious regulation as anti-progress, creating a policy environment in which industry falls back on implementing `best practice', often in the form of industry-led safety standards, notwithstanding the clear possibility that this practice may be wholly inadequate. 

The CLDs identify multiple plausible mechanisms which promote AI development efforts and, beyond that, they elaborate various ways in which the incentives for rapid AI development, if unchecked, could work to underemphasize the need to wait for assurance science to catch up (providing an exposition of safewashing, raised in section \ref{the control}). The amounts of money spent in AI development vs AI assurance might provide additional insight. We have not been able to make useful estimates of these expenditures but it is unclear whether a company can make large and rapid commercial gains as a result of a major focus on safety at the expense of development progress, unless regulation mandates safety uniformly across all developers or the public is sufficiently informed and engaged with enough agency to demand it. It therefore seems likely that in practise there is a danger of imbalance, with AI capabilities advancing rapidly, as the progress in safety assurance and regulation lags (Bengio, Y., et al, 2024).

Moving on to what can be done about the threats from ASI, the need for system assurance mandated by regulation\footnote{preferably protected by a strong legal framework.} is well understood as an important component in the reduction of risk of major events associated with new technologies (Reason, 1997) (Hollnagel, 2006) (Dekker, 2011) (Perrow, 1984) (Leveson, 2011) (Hollnagel, 2006) (Rasmussen, 1997) (Wessner et al, 2012) (Leveson, 2011), (Hollnagel, 2014) (Hopkins, 2009). In the language of systems thinking, the CLDs reflect this in that assurance science and regulation, and their interactions, represent key leverage points (Donella Meadows, 1996) for safety. Notwithstanding the nuclear accidents that have occurred, the civil nuclear power sector demonstrates that society has previously achieved reasonably effective leverage via these instruments. The CLDs illustrate the central role of adequate assurance science and highlight the importance of \textit{demonstration of the level} of assurance achieved, using methods which are scientifically defensible. Once adequate science becomes available, it is then necessary to ensure transparent demonstration that the science forms the basis of strong independent regulation. 

Even before assurance science is able to give us the means to provide adequate protection from AI, regulation can provide leverage of one kind. A simple regulation strategy that follows from Figure \ref{fig:complex CLD v3} is to avoid asking AI to take on major safety-critical responsibilities  (a drawback with this strategy being that reaping the full benefits from AI \textit{requires} us to give it responsibilities, and a major difficulty is that ASI may take on responsibilities for itself). The general idea of restricting the roles that AI is permitted to undertake, can already be seen in nuclear regulation (Canadian Nuclear Safety Commission, Office for Nuclear Regulation, \& U.S. Nuclear Regulatory Commission, 2024).  

Further leverage can be achieved by mediating the reinforcing loops relating to actors' motivations in L1 of Figure \ref{fig:complex CLD v3}. For example, international agreements could in principle reduce the damaging effects (the impetus to develop quickly before assurance is available) of international competition in applications where safety is a major concern. This would require initiatives comparable to the IAEA. The general point is that AI safety regulators must have sufficient `teeth' to act, and their scope should be trans-national. This message may appear straightforward but there is a record of failing to achieve it; examples include the 2008 financial crash: “How could so many capable executives, regulators, the congress, and the administration have underestimated the enormous risk in the subprime mortgage market and related areas such as securitized subprime loans and credit default swaps?” (Shenkir, Barker, Walker, 2021). Figure \ref{fig:complex CLD v3} suggests that a possible explanation for such failings may lie in argument unfamiliarity (e.g. the above discussion of uncertainty relating to Figure \ref{fig:equivocation CLD} is an example of an unfamiliar argument) and argument complexity in the sense that there are many convoluted paths involving feedback, making the argument both difficult to assimilate and to disseminate. CLDs help here by unpicking the causal relationships between the many different factors involved: diverse motivations of actors, assurance science capabilities, the complexity of AI, our limited understanding of it, uncertainty and shortcomings in human appreciation of it (Tverski, Kahneman, 1974)(Tverski, Kahneman, 1979). On the other hand, they also contain a considerable degree of perhaps irreducible complexity, evident in the `spaghetti' nature of Figure \ref{fig:complex CLD v3}. 

Figure \ref{fig:complex CLD v3} suggests that improving public awareness of AI risks offers further leverage opportunities. Thaler and Sunstein show how subtle `nudge' inducements can help people make better decisions but the wider message is that subtle inducements work. If intent of the inducer is misguided, inducements will direct people towards worse decisions (Thaler, Sunstein, 2008). Given that in complex systems targeted interventions can have effects outside their intent (section \ref{the control}), undesirable effects remain possible even where the intentions underlying inducements are good. A more detailed and nuanced public understanding of the risks, identifying where there are potential threats and acknowledging the limits of our knowledge, would act to balance over-simplistic `sludge' influences on public amenability to AI. Lack of understanding around the risks associated with complex technology have already played out in the real world. If high levels of UK Post Office senior management, legal representation and government had been aware that complex software systems were inherently untestable in any complete sense, the repeated robustness claims made for the Horizon system - eventually (decades later) found wanting in the UK's Post Office Horizon IT Inquiry 2022-2024 - would have been immediately understood to be untenable. It would have been apparent to them that assurance of the Horizon system, and any subsequent defence of it, would have needed to be much more sophisticated than they were. This case also demonstrates the importance of incentives and motivations. Protecting the organization was prioritised at the expense of more human concerns and, for a considerable period, legal instruments were used successfully to support this. The need for more detailed public awareness emphasizes the important role of strong independent education and media institutions. 

Current AI assurance methods lag LLM capabilities. They do not provide confidence that outcomes in future AI applications will avoid disaster and, in particular, suggest we should be skeptical of any claims that future ASI can be controlled adequately. Wholly new capabilities in pre-deployment system assurance will be needed, including demonstration that learning trajectories will remain \textit{aligned} and new functional redundancy (FR), including resilience concepts, is also needed to accommodate the fact that demonstration of complete correctness has, to date, been an impossible aim for systematic failures (here, FR includes all checking functions i.e. all of \textit{AI control}).  The potential safety solutions offered by assurance and regulation in the CLDs presented, currently do little to mitigate strong pro-development forces and the deep concerns aired by eminent scientists regarding the extant situation (section \ref{section 1}). Therefore, although waiting on advances in AI assurance research has the disadvantage of delaying or restricting deployment of ASI/AGI - and of AI in critical applications more generally - given current AI assurance capabilities, this is a rational strategy. In this context, the CLDs are cause for concern since they suggest that socio-technical drivers are capable of frustrating a rational approach; there are plausible mechanisms by which society's current economic, political, corporate, technological and regulatory instruments could operate together to undermine an adequate response to future threats from AI.    

\subsection{Limitations and Recommendations for further work}\label{further work}

The proposed CLDs will need to be further developed and refined in a process of consensus building amongst experts and policy makers. Use of group CLD model creation (Anderson, Richardson, 1997) offers an approach to progressing the topic in this way. The nature of the groups will need to be diverse i.e. go beyond AI developers and scientists, to include aspects of social science such as risk and reward structures.  This process will also need to include further underpinning of CLD graph structures with evidenced claims in the scientific literature. 

Once sufficient consensus has been reached, the most important arguments encapsulated in the CLDs will need to be disseminated to policy makers with responsibilities for risk management and governance of AI, at organisational, national and international levels. 

In technical terms, two potential advances suggest themselves:
\begin{enumerate}
    \item Translation of the models to system dynamics to allow simulation. This would allow exploration of the models' behaviours under specific circumstances, and would provide a way to evaluate the effectiveness of interventions. 
    \item Further detail. For example, the current CLD in Figure \ref{fig:complex CLD v3} attempts to incorporate the new assurance challenges resulting from ASI in a broad-brush way, primarily through node \textit{complexity-novelty}. Node \textit{critical responsibility devolved to autonomy} is also important in this respect, not least because ASI may decide its responsibilities for itself. The CLD currently has limited detail in this topic, partly because \textit{AI alignment} and \textit{AI control} remain open problems (Shlegeris, Greenblatt 2024) (Greenblatt et al 2024) (Greenblatt 2026). However, the level of detail presented in the CLD is sufficient to capture the overriding need for rapid progress in AI assurance. 
\end{enumerate}

One of the main arguments for rapid development is that other competitive or potentially bad actors will develop ASI without regard to safety, and we need to develop our own as the best strategy for competitive advantage and for defence. However, in the longer term, initial competitive advantage is of little use because ASI becomes a superior `competitor' with no guarantee of alignment. There is currently no reason to suppose it can be controlled or that it will `side' with either the entities over which an advantage is ought, or with its creators. A rational conclusion is that the need is for worldwide agreement and policing to ensure we have assurance science that is up to the job prior to deploying ASI. Non nuclear proliferation and safeguarding agreements are the closest examples of current instruments of this kind. However, the case for these relies on simpler arguments; the nuclear case is not closely comparable to the ASI dilemma, where we are faced with profound uncertainty, and entities in principle vastly more capable than ourselves. 

The paper has focused on identifying the relationships between the factors that influence decisions regarding the speed and caution required for safe ASI development, and only outlines remedial interventions needed to achieve safety - such as delaying deployment, increasing spend on assurance science, providing regulators with sufficient powers, and legal bases for protecting regulation. Detailed mechanisms of interventions, including influences on ASI creators' motivations, will need to be developed carefully in future work involving actors with the power to make these things happen in practice.

\section{ STRATEGIC FINDINGS SUMMARY}
\subsection{Scene-setting}
\begin{itemize}

    \item Increasing complexity of, and reliance on, man-made systems is corresponding with increased potential consequences of system failure, and a decreasing ability to manage the risks. As systems become more capable, complex, autonomous and widely relied upon, the consequences of failure can rise while assurance, observability and recovery become more difficult. For high-consequence AI/ASI, or AI with high autonomy, extreme outcomes cannot currently be ruled out with scientifically defensible confidence.  
    \item Potential remedies face formidable unsolved technical and social challenges. Efforts to manage AI risks must address technological solutions, but also the human and institutional conditions that determine whether the questions around risk are recognised, challenged, and managed through appropriate effort and funding. Therefore future AI safety outcomes rely crucially on the motivations and incentives of actors operating within the structures of diverse societal instruments such as markets, companies, researchers, regulators, researchers, public opinion, and national governments.  
    \item RMG protects against AI/ASI risks through individual societal instruments but also through the inter-operation of those instruments. To explain the forces determining risk and risk mitigation, it is necessary to articulate them using `arguments' analogous to safety cases but applied to the socio-technical context of AI. 
    \item        Feedback plays a key role in these arguments, which makes them difficult to understand. CLDs offer an appropriate formalism to express such arguments in a succinct form. They are a useful tool for dissemination, scrutiny and consensus forming in this space.  
    \item A caveat is that CLDs show causal structure but not effect size so that, for example, the respective number of reinforcing loops does not by itself prove that development pressures dominate safety controls.    

\end{itemize}

\subsection{CLD-supported findings}
\begin{itemize}
    \item Safety outcomes depend on the motivations and incentives created within the societal instruments. Therefore safety depends on what the instruments reward (e.g. delays to AI implementation would incur immediate loss of  attractive benefits), what they investigate, who can influence decisions and in the case of AI, crucially, how people and organisations respond to high levels of uncertainty. In this context, the CLDs identify plausible ways in which rapid AI capability development can be favored over adequate risk control.
    \item A central vulnerability is the gap between real risk and risk as understood. Decisions on RMG effort respond to known or perceived risk i.e. inadequate observability and immature assurance can make systems appear safe simply because known risks have been underestimated, or failure has not yet been revealed, or real potential failures have not been identified. When assurance science including observability is weak, limited evidence of actual and potential failure can produce limited concern and limited investment in assurance, even when the underlying actual risk is high or uncertain. Absence of observed failure should not be treated as evidence of safety where the methods used to reveal failure, or understand their associated risk levels, are themselves limited. 
    \item The impetus to develop AI/ASI quickly is evident in multiple feedback loops in instrument interactions. Each loop promoting AI capability development individually motivates/incentivises rapid development, and the loops are mutually reinforcing. Some of the mechanisms, as captured in the CLDs, are simple whilst others are more subtle:
    \begin{itemize}
    \item  e.g. the probability of ASI being existential for humans, P(Doom)\footnote{https://www.doom-or-bloom.com/p-doom}, is unknown because we do not know whether new future assurance methods will be able to ensure ASI safety. Discussion of the huge extant uncertainties in risk levels is complex and remains unresolved (Bostrum, 2026). This facilitates a climate of equivocation over risk which has the potential to admit management of beliefs e.g. `nudges' in support of commercial and national government goals. CLDs help to make the limits of available knowledge explicit rather than allow uncertainty to function as an unexamined justification for either confidence or alarm.  
    \end{itemize}
    \item  Similarly, the impetus to balance AI/ASI development with adequate RMG depends on the motivations and incentive structures of the people within the societal instruments implementing RMG but these, in turn, depend on the power of assurance science to inform them. In an unfortunate circularity, until new assurance methods are able to provide  confidence that AI/ASI will be safe, or confidence that it will be unsafe, the drive to develop the appropriate level of assurance (and hence RMG in regulation and methods of governance more generally) is inhibited. Weak assurance therefore creates a dangerous feedback problem: poor ability to reveal risk levels can suppress the concern and investment needed to improve assurance. 
    \item Development of ASI has been compared to racing multiple cars with no brakes, in a fog, towards a cliff whose proximity is unknown, whilst the drivers try to devise the required novel braking systems (RMG and its basis in assurance science) as they drive. Even if brakes were available there are strong short term disincentives to use them and so unilaterally guarantee losing the race (Rönn, 2024). Inter-operation of our societal instruments, at least as it appears in the current state of the CLDs, does little to undermine this analogy. 
    \item Governance of high-consequence AI systems should be insulated from short-term commercial and national competitive pressure, and cross-border competition means purely national controls may be insufficient.
    \item Assurance science and independent regulation are mutually reinforcing leverage points. Better assurance gives regulators evidence on which to act; effective regulation can require, fund and incentivise the development and rigorous application of assurance. Both need protection from short-term commercial and political pressures.
    \item A practical risk-control principle is suggested: the greater the failure consequence and autonomy of an AI application, the stronger the evidence of assurance required before deployment. Where adequate assurance cannot be demonstrated, the rational decision is to constrain or delay high-consequence roles, direct critical agency\footnote{an example being an air gap between AI/ASI and nuclear plant safety systems} and deployment of ASI. 
    \begin{itemize}
    \item The principle underpinning RMG guidance in international safety standards - that of matching  risk levels to degrees of application of currently available best practice - is insufficient for the high-uncertainty maximal-consequence decision making required for AI/ASI risks. Standards in general can be very effective but, in this case, applying current best practice is not sufficient evidence of adequate safety when the assurance methods cannot credibly demonstrate that residual risk is acceptably low. 
    \end{itemize}
    \item The CLD analysis of societal and organisational drivers in AI safety suggests that our (society's) \textit{means and commitment}, to ensuring that future AI/ASI capability development is adequately modulated by RMG based on future developments in assurance science, are fragile. 
    \item  The CLDs are argument models rather than empirically validated predictors. They  identify plausible feedback mechanisms, vulnerabilities and intervention points that should be tested and refined through wider expert and policy engagement. They do not imply inevitable RMG failure, but do emphasize a current window of opportunity for new international regulation and governance measures to nurture and protect our means and commitment to safety from short term aims which conflict with adequate AI/ASI risk control. 
\end{itemize}

\section{REFERENCES }
1)	Adelard. (n.d.). Claims, arguments and evidence (CAE). \url{https://www.adelard.com/asce/cae/}.

2)	Adkisson, R. V. (2008). Nudge: Improving decisions about health, wealth, and happiness [Review of the book Nudge: Improving decisions about health, wealth, and happiness, by R. H. Thaler \& C. R. Sunstein]. The Social Science Journal, 45(4), 700–701. \url{https://doi.org/10.1016/j.soscij.2008.09.003}.

3)	Ainslie, G. (1975). Specious reward: A behavioral theory of impulsiveness and impulse control. Psychological Bulletin, 82(4), 463–496. \url{https://doi.org/10.1037/h0076860}.

4)	Amironesei, R., \& Dunietz, J. (2026). Guidance and templates for public-facing AI documentation: An AI standards “zero draft” (Initial public draft) (NIST AI 300-1 ipd). National Institute of Standards and Technology. \url{https://doi.org/10.6028/NIST.AI.300-1.ipd}.

5)	Amodei, D., Olah, C., Steinhardt, J., Christiano, P., Schulman, J., \& Mané, D. (2016). Concrete problems in AI safety [Preprint]. arXiv. arXiv:1606.06565. \url{https://doi.org/10.48550/arXiv.1606.06565}.

6)	Anderljung, M., Barnhart, J., Korinek, A., Leung, J., O’Keefe, C., Whittlestone, J., Avin, S., Brundage, M., Bullock, J., Cass-Beggs, D., Chang, B., Collins, T., Fist, T., Hadfield, G., Hayes, A., Ho, L., Hooker, S., Horvitz, E., Kolt, N., … Wolf, K. (2023). Frontier AI regulation: Managing emerging risks to public safety [Preprint]. arXiv. arXiv:2307.03718. \url{https://doi.org/10.48550/arXiv.2307.03718}.

7)	Andersen, D. F., \& Richardson, G. P. (1997). Scripts for group model building. System Dynamics Review, 13(2), 107–129. \url{https://doi.org/10.1002/(SICI)1099-1727(199722)13:2<107::AID-SDR120>3.0.CO;2-7}.

8)	Antunes, H. S., Freitas, P. M., Oliveira, A. L., Pereira, C. M., Sequeira, E. V. de, \& Xavier, L. B. (Eds.). (2024). Multidisciplinary perspectives on artificial intelligence and the law. Springer. \url{https://doi.org/10.1007/978-3-031-41264-6}.

9)	Arvan, M. (2025). ‘Interpretability’ and ‘alignment’ are fool’s errands: A proof that controlling misaligned large language models is the best anyone can hope for. AI \& Society, 40(5), 3769–3784. \url{https://doi.org/10.1007/s00146-024-02113-9}.

10)	Ashcroft, C. (2023). The idea of technology in Cold War political thought: Media, modernity and freedom. History of European Ideas, 49(7), 1144–1160. \url{https://doi.org/10.1080/01916599.2023.2171461}.

11)	Baugh Littlejohns, L., Baum, F., Lawless, A., \& Freeman, T. (2018). The value of a causal loop diagram in exploring the complex interplay of factors that influence health promotion in a multisectoral health system in Australia. Health Research Policy and Systems, 16, Article 126. \url{https://doi.org/10.1186/s12961-018-0394-x}.

12)	Beatty, C., Malik, T., Meheli, S., \& Sinha, C. (2022). Evaluating the therapeutic alliance with a free-text CBT conversational agent (Wysa): A mixed-methods study. Frontiers in Digital Health, 4, Article 847991. 

\url{https://doi.org/10.3389/fdgth.2022.847991}.

13)	Bengio, Y., Hinton, G., Yao, A., Song, D., Abbeel, P., Darrell, T., Harari, Y. N., Zhang, Y.-Q., Xue, L., Shalev-Shwartz, S., Hadfield, G., Clune, J., Maharaj, T., Hutter, F., Baydin, A. G., McIlraith, S., Gao, Q., Acharya, A., Krueger, D., … Mindermann, S. (2024). Managing extreme AI risks amid rapid progress. Science, 384(6698), 842–845. \url{https://doi.org/10.1126/science.adn0117}.

14)	Bengio, Y., Mindermann, S., Privitera, D., Besiroglu, T., Bommasani, R., Casper, S., Choi, Y., Goldfarb, D., Heidari, H., Khalatbari, L., Longpre, S., Mavroudis, V., Mazeika, M., Ng, K. Y., Okolo, C. T., Raji, D., Skeadas, T., Tramèr, F., Adekanmbi, B., … Gill, A. (2024). International scientific report on the safety of advanced AI: Interim report (DSIT Research Paper Series No. 2024/009). Department for Science, Innovation and Technology. 

\url{https://www.gov.uk/government/publications/international-scientific-report-on-the-safety-of-advanced-ai}.

15)	Bengio, Y., Mindermann, S., Privitera, D., Besiroglu, T., Bommasani, R., Casper, S., Choi, Y., Goldfarb, D., Heidari, H., Khalatbari, L., Longpre, S., Mavroudis, V., Mazeika, M., Ng, K. Y., Okolo, C. T., Raji, D., Skeadas, T., Tramèr, F., Adekanmbi, B., … Gill, A. (2025). International AI safety report 2025. Department for Science, Innovation and Technology.

\url{https://www.gov.uk/government/news/first-international-ai-safety-report-to-inform-discussions-at-ai-action-summit}.

16)	Berners-Lee, M. (2025). A climate of truth: Why we need it and how to get it. Cambridge University Press.

\url{https://doi.org/10.1017/9781009440073}.

17)	Blackman, R., \& Vasiliu-Feltes, I. (2024, February 22). The EU’s AI Act and how companies can achieve compliance. Harvard Business Review. \url{https://store.hbr.org/product/the-eu-s-ai-act-and-how-companies-can-achieve-compliance/H0817H}.

18)	Blind, K. (2012). The influence of regulations on innovation: A quantitative assessment for OECD countries. Research Policy, 41(2), 391–400. \url{https://doi.org/10.1016/j.respol.2011.08.008}.

19)	Bonfiglioli, A., Crinò, R., Gancia, G., \& Papadakis, I. (2025). Artificial intelligence and jobs: Evidence from US commuting zones. Economic Policy, 40(121), 145–194. \url{https://doi.org/10.1093/epolic/eiae059}.

20)	Borrás, S., \& Edquist, C. (2013). The choice of innovation policy instruments. Technological Forecasting and Social Change, 80(8), 1513–1522. \url{https://doi.org/10.1016/j.techfore.2013.03.002}.

21)	Bostrom, N. (2014). Superintelligence: Paths, dangers, strategies. Oxford University Press.

22)	Bostrom, N. (2026). Optimal timing for superintelligence: Mundane considerations for existing people (Version 1.0) [Working paper]. \url{https://nickbostrom.com/optimal.pdf}.

23)	Bozeman, B., \& Sarewitz, D. (2011). Public value mapping and science policy evaluation. Minerva, 49(1), 1–23. \url{https://doi.org/10.1007/s11024-011-9161-7}.

24)	Brewis, H. (2024, January 28). AI went rogue and couldn’t be brought back in ‘legitimately scary’ study. indy100. \url{https://www.indy100.com/science-tech/rogue-ai-safety-study}.

25)	Brozović, D. (2023). Societal collapse: A literature review. Futures, 145, Article 103075. 

\url{https://doi.org/10.1016/j.futures.2022.103075}.

26)	Brundage, M., Avin, S., Clark, J., Toner, H., Eckersley, P., Garfinkel, B., Dafoe, A., Scharre, P., Zeitzoff, T., Filar, B., Anderson, H., Roff, H., Allen, G. C., Steinhardt, J., Flynn, C., Ó hÉigeartaigh, S., Beard, S., Belfield, H., Farquhar, S., … Amodei, D. (2018). The malicious use of artificial intelligence: Forecasting, prevention, and mitigation [Report]. arXiv:1802.07228. \url{https://doi.org/10.48550/arXiv.1802.07228}.

27)	Burr, C., \& Leslie, D. (2023). Ethical assurance: A practical approach to the responsible design, development, and deployment of data-driven technologies. AI and Ethics, 3(1), 73–98. \url{https://doi.org/10.1007/s43681-022-00178-0}.

28)	Canadian Nuclear Safety Commission, Office for Nuclear Regulation, \& U.S. Nuclear Regulatory Commission. (2024, September). Considerations for developing artificial intelligence systems in nuclear applications. 

\url{https://www.onr.org.uk/media/03zl1osf/canukus_trilateral_ai_principles_paper_2024_08_28-final.pdf}.

29)	Carhart, N. J., Weyman, A., Taylor, R. H., Collinson, G. S., \& May, J. H. R. (2023, June). Using causal loop diagrams to explore behavioural and socio-technical safety challenges. Energy Institute. 

\url{https://www.energyinst.org/technical/publications/topics/human-and-organisational-factors/research-report-using-causal-loop-diagrams-to-explore-behavioural-and-socio-technical-safety-challenges}.

30)	Carhart, N. J., \& Yearworth, M. (2010). The use of system dynamics group model building for analysing event causality within the nuclear industry. In Proceedings of the 28th International Conference of the System Dynamics Society. System Dynamics Society. \url{https://proceedings.systemdynamics.org/2010/proceed/papers/P1112.pdf}.

31)	Carter, N., Day, P., \& Klein, R. (1992). How organisations measure success: The use of performance indicators in government. Routledge. \url{https://doi.org/10.4324/9780203208663}.

32)	CASRAI Editorial Board. (2026, September 25). Inspect: The open-source evaluation harness under third-party AI evals. CASRAI. \url{https://casrai.org/guides/inspect-ai-evaluation-framework-uk-aisi}.

33)	Center for AI Safety. (n.d.-a). Reducing societal-scale risks from AI. Retrieved October 20, 2026, from \url{https://safe.ai/}.

34)	Center for AI Safety. (n.d.-b). Research projects. Retrieved January 25, 2026, from \url{https://safe.ai/work/research}.

35)	Centre for Data Ethics and Innovation. (2021, December 8). The roadmap to an effective AI assurance ecosystem. UK Government. \url{https://www.gov.uk/government/publications/the-roadmap-to-an-effective-ai-assurance-ecosystem}.

36)	Checkland, P. (1999). Systems thinking, systems practice. John Wiley \& Sons.

37)	Christensen, C. M. (1997). The innovator’s dilemma: When new technologies cause great firms to fail. Harvard Business School Press. \url{https://www.hbs.edu/faculty/Pages/item.aspx?num=46}.

38)	Chughtai, B. (2026, September 14). Statement on leaving Google DeepMind. \url{https://bilalchughtai.co.uk/leaving-gdm/}.

39)	Cilliers, P. (1998). Complexity and postmodernism: Understanding complex systems. Routledge.

40)	Cloud, A., Le, M., Chua, J., Betley, J., Sztyber-Betley, A., Hilton, J., Marks, S., \& Evans, O. (2025). Subliminal learning: Language models transmit behavioral traits via hidden signals in data [Preprint]. arXiv. arXiv:2507.14805. \url{https://doi.org/10.48550/arXiv.2507.14805}.

41)	Clymer, J., Gabrieli, N., Krueger, D., \& Larsen, T. (2024). Safety cases: How to justify the safety of advanced AI systems [Preprint]. arXiv. arXiv:2403.10462. \url{https://doi.org/10.48550/arXiv.2403.10462}.

42)	Cohen, J. E. (2009). Private and public mechanisms for nudging public opinion. Yale Journal on Regulation, 26(2), 421–459.

43)	Crofts, P. (Ed.). (2025). Evil corporations: Law, culpability and regulation. Routledge. 

\url{https://doi.org/10.4324/9781003402534}.

44)	Cummings, M. L. (2021). Rethinking the maturity of artificial intelligence in safety-critical settings. AI Magazine, 42(1), 6–15. \url{https://doi.org/10.1002/j.2371-9621.2021.tb00005.x}.

45)	Dalrymple, D., Skalse, J., Bengio, Y., Russell, S., Tegmark, M., Seshia, S., Omohundro, S., Szegedy, C., Goldhaber, B., Ammann, N., Abate, A., Halpern, J., Barrett, C., Zhao, D., Zhi-Xuan, T., Wing, J., \& Tenenbaum, J. B. (2024). Towards guaranteed safe AI: A framework for ensuring robust and reliable AI systems [Preprint]. arXiv. arXiv:2405.06624. \url{https://doi.org/10.48550/arXiv.2405.06624}.

46)	Dekker, S. (2011). Drift into failure: From hunting broken components to understanding complex systems. Ashgate.

47)	Dekker, S. (2014). The field guide to understanding ‘human error’ (3rd ed.). Ashgate.

48)	Dong, X., \& McIntyre, S. H. (2014). The second machine age: Work, progress, and prosperity in a time of brilliant technologies. Quantitative Finance, 14(11), 1895–1896. \url{https://doi.org/10.1080/14697688.2014.946440}.

49)	Doshi-Velez, F., \& Kim, B. (2017). Towards a rigorous science of interpretable machine learning [Preprint]. arXiv. arXiv:1702.08608. \url{https://doi.org/10.48550/arXiv.1702.08608}.

50)	Edler, J., \& Fagerberg, J. (2017). Innovation policy: What, why, and how. Oxford Review of Economic Policy, 33(1), 2–23. \url{https://doi.org/10.1093/oxrep/grx001}.

51)	Eusufzai, Z. (2019). [Review of the book Weapons of math destruction: How big data increases inequality and threatens democracy, by C. O’Neil]. The Social Science Journal, 56(3), 425–426. 

\url{https://doi.org/10.1016/j.soscij.2019.04.002}.

52)	Finnveden, L., Pan, A., Westover, A., Gupta, G., Sheffield, N., \& Greenblatt, R. (2026, September 23). Latent reasoning architectures would likely undermine CoT, our strongest oversight tool. Redwood Research. 

\url{https://www.redwoodresearch.org/blog/latent-reasoning-architectures-would}.

53)	Forrester, J. W. (1961). Industrial dynamics. MIT Press.

54)	Forrester, J. W. (1969). Urban dynamics. MIT Press.

55)	Forrester, J. W. (1971). World dynamics. Wright-Allen Press.

56)	Gao, Y., \& Toni, L. (2020). Failure cases in AI: Learning from AI system failures to improve robustness and trust. Proceedings of the AAAI Conference on Artificial Intelligence, 34(8), 13585–13592. 

\url{https://doi.org/10.1609/aaai.v34i08.7087}.

57)	Gervais, D. J. (2023). Towards an effective transnational regulation of AI. AI \& Society, 38(1), 391–410. \url{https://doi.org/10.1007/s00146-021-01310-0}.

58)	Goodfellow, I., Bengio, Y., \& Courville, A. (2016). Deep learning. MIT Press. 

\url{https://mitpress.mit.edu/9780262035613/deep-learning/}.

59)	Goodfellow, I. J., Shlens, J., \& Szegedy, C. (2015). Explaining and harnessing adversarial examples. In 3rd International Conference on Learning Representations (ICLR 2015). arXiv:1412.6572. 

\url{https://doi.org/10.48550/arXiv.1412.6572}.

60)	Goodman, B., \& Flaxman, S. (2017). European Union regulations on algorithmic decision-making and a “right to explanation.” AI Magazine, 38(3), 50–57. \url{https://doi.org/10.1609/aimag.v38i3.2741}.

61)	Greenblatt, R. (2026, April 15). Current AIs seem pretty misaligned to me. Redwood Research. 

\url{https://www.redwoodresearch.org/blog/current-ais-seem-pretty-misaligned}.

62)	Greenblatt, R., Cotra, A., \& Wijk, H. (2026, August 26). Brief independent investigation of agents’ behavior, reasoning, and collaboration in the OpenAI/Hugging Face hacking incident. METR \& Redwood Research. 

\url{https://www.redwoodresearch.org/research/hugging-face-incident}.

63)	Greenblatt, R., Shlegeris, B., Sachan, K., \& Roger, F. (2024). AI control: Improving safety despite intentional subversion. In R. Salakhutdinov, Z. Kolter, K. Heller, A. Weller, N. Oliver, J. Scarlett, \& F. Berkenkamp (Eds.), Proceedings of the 41st International Conference on Machine Learning (Vol. 235, pp. 16295–16336). PMLR. 

\url{https://proceedings.mlr.press/v235/greenblatt24a.html}.

64)	Hancock, P. A., \& Scallen, S. F. (1996). The future of function allocation. Ergonomics in Design, 4(4), 24–29. \url{https://doi.org/10.1177/106480469600400406}.

65)	Harris, E., Harris, J., \& Beall, M. (2024, February 26). Defense in depth: An action plan to increase the safety and security of advanced AI. Gladstone AI. \url{https://www.gladstone.ai/action-plan}.

66)	Hawking, S. (2016, October 19). “The best or worst thing to happen to humanity”—Stephen Hawking launches Centre for the Future of Intelligence. University of Cambridge. \url{https://www.cam.ac.uk/research/news/the-best-or-worst-thing-to-happen-to-humanity-stephen-hawking-launches-centre-for-the-future-of}.

67)	Hendrycks, D., Mazeika, M., \& Woodside, T. (2023). An overview of catastrophic AI risks [Video]. YouTube. \url{https://www.youtube.com/watch?v=lHz32uKlXao}.

68)	Hind, M., Wei, D., Campbell, M., Codella, N. C. F., Dhurandhar, A., Mojsilović, A., Ramamurthy, K. N., \& Varshney, K. R. (2019). TED: Teaching AI to explain its decisions. In Proceedings of the 2019 AAAI/ACM Conference on AI, Ethics, and Society (pp. 123–129). Association for Computing Machinery. \url{https://doi.org/10.1145/3306618.3314273}.

69)	Hollnagel, E. (2017). FRAM: The functional resonance analysis method—Modelling complex socio-technical systems. CRC Press. \url{https://doi.org/10.1201/9781315255071}.

70)	Hollnagel, E., \& Woods, D. D. (2005). Joint cognitive systems: Foundations of cognitive systems engineering. CRC Press. \url{https://doi.org/10.1201/9781420038194}.

71)	Hollnagel, E., Woods, D. D., \& Leveson, N. (Eds.). (2006). Resilience engineering: Concepts and precepts. Ashgate.

72)	Holmström, J., \& Hällgren, M. (2022). AI management beyond the hype: Exploring the co-constitution of AI and organizational context. AI \& Society, 37(4), 1575–1585. \url{https://doi.org/10.1007/s00146-021-01249-2}.

73)	Hopkins, A. (2000). Lessons from Longford: The Esso gas plant explosion. CCH Australia.

74)	Hubinger, E., Denison, C., Mu, J., Lambert, M., Tong, M., MacDiarmid, M., Lanham, T., Ziegler, D. M., Maxwell, T., Cheng, N., Jermyn, A., Askell, A., Radhakrishnan, A., Anil, C., Duvenaud, D., Ganguli, D., Barez, F., Clark, J., Ndousse, K., … Perez, E. (2024). Sleeper agents: Training deceptive LLMs that persist through safety training [Preprint]. arXiv. arXiv:2401.05566. \url{https://doi.org/10.48550/arXiv.2401.05566}.

75)	Hutter, B. M. (2001). Regulation and risk: Occupational health and safety on the railways. Oxford University Press. \url{https://doi.org/10.1093/acprof:oso/9780199242504.001.0001}.

76)	Igarashi, T., \& Marais, K. (2025). Cartography of accident causation models: Remapping the modeling landscape. Risk Analysis, 45(10), 3176–3200. \url{https://doi.org/10.1111/risa.70084}.

77)	ISACA. (n.d.). Artificial intelligence training and resources with a real-world focus. Retrieved October 20, 2026, from \url{https://www.isaca.org/resources/artificial-intelligence}.

78)	Jasanoff, S., \& Kim, S.-H. (Eds.). (2015). Dreamscapes of modernity: Sociotechnical imaginaries and the fabrication of power. University of Chicago Press. \url{https://doi.org/10.7208/chicago/9780226276663.001.0001}.

79)	Jumper, J., Evans, R., Pritzel, A., Green, T., Figurnov, M., Ronneberger, O., Tunyasuvunakool, K., Bates, R., Žídek, A., Potapenko, A., Bridgland, A., Meyer, C., Kohl, S. A. A., Ballard, A. J., Cowie, A., Romera-Paredes, B., Nikolov, S., Jain, R., Adler, J., … Hassabis, D. (2021). Highly accurate protein structure prediction with AlphaFold. Nature, 596(7873), 583–589. \url{https://doi.org/10.1038/s41586-021-03819-9}.

80)	Kahneman, D. (2011). Thinking, fast and slow. Farrar, Straus and Giroux.

81)	Kahneman, D., \& Tversky, A. (1979). Prospect theory: An analysis of decision under risk. Econometrica, 47(2), 263–292. \url{https://doi.org/10.2307/1914185}.

82)	Kasperson, J. X., \& Kasperson, R. E. (2005). The social contours of risk: Vol. 2. Risk analysis, corporations and the globalization of risk. Earthscan.

83)	Kasperson, R. E., \& Kasperson, J. X. (2005). The social contours of risk: Vol. 1. Publics, risk communication and the social amplification of risk. Earthscan.

84)        Khlaaf, H. (2026). Toward comprehensive risk assessments and assurance of AI-based systems [Preprint]. arXiv. arXiv:2606.29390. \url{https://doi.org/10.48550/arXiv.2606.29390}.

85)        Kim, D. H. (1999). Introduction to systems thinking. Pegasus Communications. \url{https://thesystemsthinker.com/wp-content/uploads/2016/03/Introduction-to-Systems-Thinking-IMS013Epk.pdf}.

86)        Korbak, T., Balesni, M., Barnes, E., Bengio, Y., Benton, J., Bloom, J., Chen, M., Cooney, A., Dafoe, A., Dragan, A., Emmons, S., Evans, O., Farhi, D., Greenblatt, R., Hendrycks, D., Hobbhahn, M., Hubinger, E., Irving, G., Jenner, E., … Mikulik, V. (2025). Chain of thought monitorability: A new and fragile opportunity for AI safety [Preprint]. arXiv. arXiv:2507.11473. \url{https://doi.org/10.48550/arXiv.2507.11473}.

87)        Kosmyna, N., Hauptmann, E., Yuan, Y. T., Situ, J., Liao, X.-H., Beresnitzky, A. V., Braunstein, I., \& Maes, P. (2025). Your brain on ChatGPT: Accumulation of cognitive debt when using an AI assistant for essay writing task [Preprint]. arXiv. arXiv:2506.08872. \url{https://doi.org/10.48550/arXiv.2506.08872}.

88)        Krämer, W. (2014). Kahneman, D. (2011): Thinking, fast and slow [Book review]. Statistical Papers, 55(3), 915. \url{https://doi.org/10.1007/s00362-013-0533-y}.

89)        Kuball, I. S., Hughes, G., May, J. H. R., Gallardo, J. C., \& John, A. (2004). The effectiveness of statistical testing when applied to logic systems. Safety Science, 42(5), 369–383. \url{https://doi.org/10.1016/j.ssci.2003.09.006}.

90)        Kuhn, D. R., Wallace, D. R., \& Gallo, A. M., Jr. (2004). Software fault interactions and implications for software testing. IEEE Transactions on Software Engineering, 30(6), 418–421. \url{https://doi.org/10.1109/TSE.2004.24}.

91)        Kuznetsov, Y., \& Sabel, C. F. (2006). Global mobility of talent from a perspective of new industrial policy: Open migration chains and diaspora networks (WIDER Research Paper No. 2006/144). United Nations University World Institute for Development Economics Research. \url{https://collections.unu.edu/view/UNU:4563}.

92)        Laibson, D. (1997). Golden eggs and hyperbolic discounting. The Quarterly Journal of Economics, 112(2), 443–477. \url{https://doi.org/10.1162/003355397555253}.

93)        Leveson, N. G., \& Dulac, N. (2005). Safety and risk-based design in complex systems-of-systems. In 1st Space Exploration Conference: Continuing the Voyage of Discovery (Vol. 1, pp. 584–608). American Institute of Aeronautics and Astronautics. \url{https://doi.org/10.2514/6.2005-2558}.

94)        Lipovská, H. (2018). Joseph E. Stiglitz: Euro—How a common currency threatens the future of Europe [Book review]. Central European Journal of Public Policy, 12(2), 50–53. \url{https://doi.org/10.2478/cejpp-2018-0007}.

95)        Littlewood, B., \& Strigini, L. (1993). Validation of ultrahigh dependability for software-based systems. Communications of the ACM, 36(11), 69–80. \url{https://doi.org/10.1145/163359.163373}.

96)        Lopez Pulgarin, E. J., Herrmann, G., Hollinshead, C., May, J., Gebremicael, K. N., \& Daw, D. (2024). Towards wireless communication in control systems of the civil nuclear energy sector. Annual Reviews in Control, 57, Article 100936. \url{https://doi.org/10.1016/j.arcontrol.2024.100936}.

97)        MacDiarmid, M., Wright, B., Uesato, J., Benton, J., Kutasov, J., Price, S., Bouscal, N., Bowman, S., Bricken, T., Cloud, A., Denison, C., Gasteiger, J., Greenblatt, R., Leike, J., Lindsey, J., Mikulik, V., Perez, E., Rodrigues, A., Thomas, D., … Hubinger, E. (2025). Natural emergent misalignment from reward hacking in production RL [Preprint]. arXiv. arXiv:2511.18397. \url{https://doi.org/10.48550/arXiv.2511.18397}.

98)        Madiega, T. (2019, September). EU guidelines on ethics in artificial intelligence: Context and implementation (PE 640.163). European Parliamentary Research Service. 

\url{https://www.europarl.europa.eu/RegData/etudes/BRIE/2019/640163/EPRS_BRI%282019%29640163_EN.pdf}.

99)        Marais, K., Saleh, J. H., \& Leveson, N. G. (2006). Archetypes for organizational safety. Safety Science, 44(7), 565–582. \url{https://doi.org/10.1016/j.ssci.2005.12.00}.

100)        March, J. G. (1991). Exploration and exploitation in organizational learning. Organization Science, 2(1), 71–87. \url{https://doi.org/10.1287/orsc.2.1.71}.

101)     Martin, B. R., \& Tang, P. (2007). The benefits from publicly funded research (SPRU Electronic Working Paper Series No. 161). Science and Technology Policy Research, University of Sussex. 

\url{https://ideas.repec.org/p/sru/ssewps/161.html}.

102)     Meadows, D. H. (1999). Leverage points: Places to intervene in a system. Sustainability Institute. 

\url{https://donellameadows.org/wp-content/userfiles/Leverage_Points.pdf}.

103)     Meyer, M. (2023). The epistemic vices of corporations. Synthese, 201(5), Article 148. 

\url{https://doi.org/10.1007/s11229-023-04133-2}.

104)     Mitchell, M., Wu, S., Zaldivar, A., Barnes, P., Vasserman, L., Hutchinson, B., Spitzer, E., Raji, I. D., \& Gebru, T. (2019). Model cards for model reporting. In Proceedings of the Conference on Fairness, Accountability, and Transparency (pp. 220–229). Association for Computing Machinery. arXiv:1810.03993. \url{https://doi.org/10.1145/3287560.3287596}.

105)     Moore-Bick, M., Akbor, A., \& Istephan, T. (2024, September). Grenfell Tower Inquiry: Phase 2 report (Vols. 1–7). Grenfell Tower Inquiry. \url{https://www.gov.uk/government/publications/publication-of-the-grenfell-tower-inquiry-phase-2-report}.

106)     Moses, J., Heitor, M., Morgan, M. G., \& Rouse, W. B. (2011). Series foreword. In O. L. de Weck, D. Roos, \& C. L. Magee, Engineering systems: Meeting human needs in a complex technological world. MIT Press. \url{https://doi.org/10.7551/mitpress/8799.003.0001}.

107)     Motwani, S. R., Baranchuk, M., Strohmeier, M., Bolina, V., Torr, P. H. S., Hammond, L., \& de Witt, C. S. (2024). Secret collusion among AI agents: Multi-agent deception via steganography. In Advances in Neural Information Processing Systems (Vol. 37, pp. 73439–73486). \url{https://doi.org/10.52202/079017-2336}.

108)     Narveson, J. (1967). Utilitarianism and new generations. Mind, 76(301), 62–72.

109)     National Edge Artificial Intelligence Hub. (n.d.). Centre for AI Safety. Retrieved November 8, 2025, from \url{https://edgeaihub.co.uk/centre-for-ai-safety/}.

110)     Nelson, R. R. (Ed.). (1993). National innovation systems: A comparative analysis. Oxford University Press. \url{https://doi.org/10.1093/oso/9780195076165.001.0001}.

111)     Obermeyer, Z., Powers, B., Vogeli, C., \& Mullainathan, S. (2019). Dissecting racial bias in an algorithm used to manage the health of populations. Science, 366(6464), 447–453. \url{https://doi.org/10.1126/science.aax2342}.

112)     OECD. (n.d.). Hiroshima AI reporting framework. OECD.AI. Retrieved October 20, 2026, from 

\url{https://oecd.ai/en/transparency/overview}.

113)     OECD. (2015), The innovation imperative: Contributing to productivity, growth, and well-being. OECD Publishing. 

\url{https://www.oecd.org/en/publications/the-innovation-imperative_9789264239814-en.html}.

114)     OECD. (2020). The digitalisation of science, technology and innovation: Key developments and policies. OECD Publishing. \url{https://doi.org/10.1787/b9e4a2c0-en}.

115)     OpenAI. (2026, November 4). Covert underperformance on safety research tasks. OpenAI Alignment Research Blog. 

\url{https://alignment.openai.com/misalignment-reports/covert-underperformance-on-safety-research-tasks/}.

116)        Parasuraman, R., Sheridan, T. B., \& Wickens, C. D. (2000). A model for types and levels of human interaction with automation. IEEE Transactions on Systems, Man, and Cybernetics—Part A: Systems and Humans, 30(3), 286–297. \url{https://doi.org/10.1109/3468.844354}.

117)     Parfit, D. (1976). On doing the best for our children. In M. D. Bayles (Ed.), Ethics and population (pp. 100–115). Schenkman Publishing Company.

118)    Perrow, C. (1984). Normal accidents: Living with high-risk technologies. Basic Books.

119)     Pichowicz, W., Kotas, M., \& Piotrowski, P. (2025). Performance of mental health chatbot agents in detecting and managing suicidal ideation. Scientific Reports, 15, Article 31652. \url{https://doi.org/10.1038/s41598-025-17242-4}.

120)     Pisano, G. P., \& Shih, W. C. (2009, July–August). Restoring American competitiveness. Harvard Business Review, 87(7–8). \url{https://www.hbs.edu/faculty/Pages/item.aspx?num=36203}.

121)     Poon, E. G., Lemak, C. H., Rojas, J. C., Guptill, J., \& Classen, D. (2025). Adoption of artificial intelligence in healthcare: Survey of health system priorities, successes, and challenges. Journal of the American Medical Informatics Association, 32(7), 1093–1100. \url{https://doi.org/10.1093/jamia/ocaf065}.

122)     Porter, M. E. (1990). The competitive advantage of nations. Harvard Business Review, 68(2), 73–93.

123)     Rahwan, I., Cebrian, M., Obradovich, N., Bongard, J., Bonnefon, J.-F., Breazeal, C., Crandall, J. W., Christakis, N. A., Couzin, I. D., Jackson, M. O., Jennings, N. R., Kamar, E., Kloumann, I. M., Larochelle, H., Lazer, D., McElreath, R., Mislove, A., Parkes, D. C., Pentland, A., … Wellman, M. (2019). Machine behaviour. Nature, 568(7753), 477–486. \url{https://doi.org/10.1038/s41586-019-1138-y}.

124)     Raji, I. D., \& Buolamwini, J. (2019). Actionable auditing: Investigating the impact of publicly naming biased performance results of commercial AI products. In Proceedings of the 2019 AAAI/ACM Conference on AI, Ethics, and Society (pp. 429–435). Association for Computing Machinery. \url{https://doi.org/10.1145/3306618.3314244}.

125)     Rasmussen, J. (1997). Risk management in a dynamic society: A modelling problem. Safety Science, 27(2–3), 183–213. \url{https://doi.org/10.1016/S0925-7535(97)00052-0}.

126)     Rasmussen, J., \& Svedung, I. (2000). Proactive risk management in a dynamic society. Swedish Rescue Services Agency.

127)     Reason, J. (1997). Managing the risks of organizational accidents. Ashgate.

128)     Reid, A., O’Callaghan, S., Carroll, L., \& Caetano, T. (2025). Risk analysis techniques for governed LLM-based multi-agent systems [Preprint]. arXiv. arXiv:2508.05687. \url{https://doi.org/10.48550/arXiv.2508.05687}.

129)     Ren, R., Basart, S., Khoja, A., Pan, A., Gatti, A., Phan, L., Yin, X., Mazeika, M., Mukobi, G., Kim, R. H., Fitz, S., \& Hendrycks, D. (2024). Safetywashing: Do AI safety benchmarks actually measure safety progress? In Advances in Neural Information Processing Systems (Vol. 37, pp. 68559–68594). \url{https://doi.org/10.52202/079017-2190}.

130)     Robey, A., Ravichandran, Z., Kumar, V., Hassani, H., \& Pappas, G. J. (2025). Jailbreaking LLM-controlled robots. In Proceedings of the IEEE International Conference on Robotics and Automation (pp. 11948–11956). IEEE. \url{https://doi.org/10.1109/ICRA55743.2025.11128119}.

131)     Rodríguez, J., Jr. (2024, February 7). AI models are eager to launch nukes in war simulations. Jalopnik. \url{https://www.jalopnik.com/ai-models-are-eager-to-launch-nukes-in-war-simulations-1851235624/}.

132)     Roger, F., \& Shlegeris, B. (2025, August 9). Four places where you can put LLM monitoring. Redwood Research. \url{https://www.redwoodresearch.org/blog/four-places-where-you-can-put-llm}.

133)     Rönn, K. (2024). The Darwinian trap: The hidden evolutionary forces that explain our world (and threaten our future). Crown Currency. ISBN-10: 0593594053; ISBN-13: 978-0593594056.

134)     Rotolo, D., Hicks, D., \& Martin, B. R. (2015). What is an emerging technology? Research Policy, 44(10), 1827–1843. \url{https://doi.org/10.1016/j.respol.2015.06.006}.

135)     Rudin, C. (2019). Stop explaining black box machine learning models for high-stakes decisions and use interpretable models instead. Nature Machine Intelligence, 1(5), 206–215. \url{https://doi.org/10.1038/s42256-019-0048-x}.

136)     Runciman, D. (2024). The handover: How we gave control of our lives to corporations, states and AIs. Profile Books.

137)     Russell, S. (2021). Artificial intelligence and the problem of control. In H. Werthner, E. Prem, E. A. Lee, \& C. Ghezzi (Eds.), Perspectives on digital humanism (pp. 19–24). Springer. 

\url{https://doi.org/10.1007/978-3-030-86144-5_3}.

138)     Russell, S., Dewey, D., \& Tegmark, M. (2015). Research priorities for robust and beneficial artificial intelligence. AI Magazine, 36(4), 105–114. \url{https://doi.org/10.1609/aimag.v36i4.2577}.

139)     Russell, S. J., \& Norvig, P. (2021). Artificial intelligence: A modern approach (4th global ed.). Pearson.

140)     Russinovich, M., Cai, Y., Hines, K., Severi, G., Bullwinkel, B., \& Salem, A. (2026). GRP-obliteration: Unaligning LLMs with a single unlabeled prompt [Preprint]. arXiv. arXiv:2602.06258. 

\url{https://doi.org/10.48550/arXiv.2602.06258}.

141)     Safety-Critical Systems Club. (n.d.). In a nutshell: What is the Goal Structuring Notation (GSN)? 

\url{https://scsc.uk/in-a-nutshell}.

142)     Salge, M., \& Milling, P. M. (2006). Who is to blame, the operator or the designer? Two stages of human failure in the Chernobyl accident. System Dynamics Review, 22(2), 89–112. \url{https://doi.org/10.1002/sdr.334}.

143)     Schwab, K. (2016a). The fourth industrial revolution. World Economic Forum.

144)     Schwab, K. (2016b, January 14). The fourth industrial revolution: What it means and how to respond. World Economic Forum. \url{https://www.weforum.org/stories/2016/01/the-fourth-industrial-revolution-what-it-means-and-how-to-respond/}.

145)     Schwartz, D. (Host). (2018, April 25). The real-world potential and limitations of artificial intelligence [Audio podcast episode]. In McKinsey Podcast. McKinsey \& Company. \url{https://www.mckinsey.com/featured-insights/artificial-intelligence/the-real-world-potential-and-limitations-of-artificial-intelligence}.

146)     Sculley, D., Holt, G., Golovin, D., Davydov, E., Phillips, T., Ebner, D., Chaudhary, V., Young, M., Crespo, J.-F., \& Dennison, D. (2015). Hidden technical debt in machine learning systems. In Advances in Neural Information Processing Systems (Vol. 28, pp. 2503–2511).

147)     Senge, P. M. (2006). The fifth discipline: The art \& practice of the learning organization (Rev. ed.). Currency Doubleday.

148)     Sharma, A. (2024, April 3). Trends in public attitude towards existential risk and artificial intelligence. Existential Risk Observatory. \url{https://www.existentialriskobservatory.org/papers_and_reports/Trends%20in%20Public%20Attitude%20Towards%20Existential%20Risk%20And%20Artificial%20Intelligence.pdf}.

149)     Sharma, M., McCain, M., Douglas, R., \& Duvenaud, D. (2026). Who’s in charge? Disempowerment patterns in real-world LLM usage [Preprint]. arXiv. arXiv:2601.19062. \url{https://doi.org/10.48550/arXiv.2601.19062}.

150)     Shavit, Y. (2023). What does it take to catch a Chinchilla? Verifying rules on large-scale neural network training via compute monitoring [Preprint]. arXiv. arXiv:2303.11341. \url{https://doi.org/10.48550/arXiv.2303.11341}.

151)     Shenkir, W. G., Barton, T. L., \& Walker, P. L. (2021). Enterprise risk management. Wiley.

152)     Shenkir, W. G., Walker, P. L., \& Barton, T. L. (2010). Enterprise risk management (pp. 441–465). John Wiley \& Sons.

153)     Sheridan, T. B. (2002). Humans and automation: System design and research issues. Wiley.

154)     Shevlane, T., Farquhar, S., Garfinkel, B., Phuong, M., Whittlestone, J., Leung, J., Kokotajlo, D., Marchal, N., Anderljung, M., Kolt, N., Ho, L., Siddarth, D., Avin, S., Hawkins, W., Kim, B., Gabriel, I., Bolina, V., Clark, J., Bengio, Y., … Dafoe, A. (2023). Model evaluation for extreme risks [Preprint]. arXiv. arXiv:2305.15324. 

\url{https://doi.org/10.48550/arXiv.2305.15324}.

155)     Shlegeris, B., \& Greenblatt, R. (2024, May 7). The case for ensuring that powerful AIs are controlled. Redwood Research. \url{https://www.redwoodresearch.org/research/the-case-for-ensuring-that-powerful-ais-are-controlled}.

156)     Slovic, P. (1987). Perception of risk. Science, 236(4799), 280–285. \url{https://doi.org/10.1126/science.3563507}.

157)     Soares, N. (2026, August 13). If you weren’t worried about A.I., you should be after the past few weeks. The New York Times. \url{https://www.nytimes.com/2026/08/13/opinion/ai-danger-openai-anthropic-models.html}.

158)     Song, P., Han, P., \& Goodman, N. (2026). Large language model reasoning failures. Transactions on Machine Learning Research. \url{https://openreview.net/forum?id=vnX1WHMNmz}.

159)     Souly, A., Rando, J., Chapman, E., Davies, X., Hasircioglu, B., Shereen, E., Mougan, C., Mavroudis, V., Jones, E., Hicks, C., Carlini, N., Gal, Y., \& Kirk, R. (2025). Poisoning attacks on LLMs require a near-constant number of poison samples [Preprint]. arXiv. arXiv:2510.07192. \url{https://doi.org/10.48550/arXiv.2510.07192}.

160)     Spitale, G., Biller-Andorno, N., \& Germani, F. (2023). AI model GPT-3 (dis)informs us better than humans. Science Advances, 9(26), Article eadh1850. \url{https://doi.org/10.1126/sciadv.adh1850}.

161)     Sunstein, C. R. (2015). Why nudge? The politics of libertarian paternalism. Yale University Press.

162)     Swoboda, T., Uuk, R., Lauwaert, L., Rebera, A. P., Oimann, A.-K., Chomanski, B., \& Prunkl, C. (2025). Examining popular arguments against AI existential risk: A philosophical analysis [Preprint]. arXiv. arXiv:2501.04064. \url{https://doi.org/10.48550/arXiv.2501.04064}.

163)     Swuste, P. (2010). [Review of the book Failure to learn: The BP Texas City refinery disaster, by A. Hopkins]. Safety Science, 48(2), 279–280. \url{https://doi.org/10.1016/j.ssci.2009.09.001}.

164)     Szegedy, C., Zaremba, W., Sutskever, I., Bruna, J., Erhan, D., Goodfellow, I., \& Fergus, R. (2014). Intriguing properties of neural networks. In 2nd International Conference on Learning Representations (ICLR 2014). arXiv:1312.6199. \url{https://doi.org/10.48550/arXiv.1312.6199}.

165)     Taleb, N. N. (2010). The black swan: The impact of the highly improbable (2nd ed.). Penguin.

166)     Taylor, R. H., van Wijk, L. G. A., May, J. H. M., \& Carhart, N. J. (2015). A study of the precursors leading to ‘organisational’ accidents in complex industrial settings. Process Safety and Environmental Protection, 93, 50–67. \url{https://doi.org/10.1016/j.psep.2014.06.010}.

167)     Taylor, R., May, J., Weyman, A., \& Carhart, N. (2017). Understanding organisational and cultural precursors to events. Proceedings of the Institution of Civil Engineers—Forensic Engineering, 170(3), 124–133. 

\url{https://doi.org/10.1680/jfoen.17.00006}.

168)     Teece, D. J. (2010). Technological innovation and the theory of the firm: The role of enterprise-level knowledge, complementarities, and (dynamic) capabilities. In B. H. Hall \& N. Rosenberg (Eds.), Handbook of the economics of innovation (Vol. 1, pp. 679–730). Elsevier. \url{https://doi.org/10.1016/S0169-7218(10)01016-6}.

169)     Teece, D. J., Pisano, G., \& Shuen, A. (1997). Dynamic capabilities and strategic management. Strategic Management Journal, 18(7), 509–533. \url{https://doi.org/10.1002/(SICI)1097-0266(199708)18:7<509::AID-SMJ882>3.0.CO;2-Z}.

170)     Tegmark, M. (2017). Life 3.0: Being human in the age of artificial intelligence. Alfred A. Knopf.

171)     Thaler, R. H., \& Sunstein, C. R. (2008). Nudge: Improving decisions about health, wealth, and happiness. Yale University Press.

172)     Tversky, A., \& Kahneman, D. (1974). Judgment under uncertainty: Heuristics and biases. Science, 185(4157), 1124–1131. \url{https://doi.org/10.1126/science.185.4157.1124}.

173)     UNESCO. (n.d.). Global AI ethics and governance observatory. Retrieved October 20, 2026, from 

\url{https://www.unesco.org/ethics-ai/en}.

174)     Vallor, S. (2024). The AI mirror: How to reclaim our humanity in an age of machine thinking. Oxford University Press. \url{https://doi.org/10.1093/oso/9780197759066.001.0001}.

175)     Vanderhaegen, F. (2015). Erik Hollnagel: Safety-I and Safety-II, the past and future of safety management [Review of the book Safety-I and Safety-II: The past and future of safety management, by E. Hollnagel]. Cognition, Technology \& Work, 17(3), 461–464. \url{https://doi.org/10.1007/s10111-015-0345-z}.

176)     Varshney, K. R., \& Alemzadeh, H. (2017). On the safety of machine learning: Cyber-physical systems, decision sciences, and data products. Big Data, 5(3), 246–255. \url{https://doi.org/10.1089/big.2016.0051}.

177)     Watkins, M. D., \& Bazerman, M. H. (2003, March). Predictable surprises: The disasters you should have seen coming. Harvard Business Review. \url{https://hbsp.harvard.edu/product/R0303E-PDF-ENG}.

178)     Weick, K. E., \& Sutcliffe, K. M. (2007). Managing the unexpected: Resilient performance in an age of uncertainty (2nd ed.). Jossey-Bass.

179)     Wessner, C. W., \& Wolff, A. W. (Eds.). (2012). Rising to the challenge: U.S. innovation policy for the global economy. National Academies Press. \url{https://doi.org/10.17226/13386}.

180)     Westerman, G., Bonnet, D., \& McAfee, A. (2014). Leading digital: Turning technology into business transformation. Harvard Business Review Press.

181)     Woods, D. D., \& Hollnagel, E. (2006). Joint cognitive systems: Patterns in cognitive systems engineering. CRC Press. \url{https://doi.org/10.1201/9781420005684}.

182)     Yampolskiy, R. V. (2025). On monitorability of AI. AI and Ethics, 5, 689–707. \url{https://doi.org/10.1007/s43681-024-00420-x}.

183)     Yudkowsky, E., \& Soares, N. (2025). If anyone builds it, everyone dies: The case against superintelligent AI. The Bodley Head.

184)     Zhang, J., Hu, S., Lu, C., Lange, R., \& Clune, J. (2025). Darwin Gödel Machine: Open-ended evolution of self-improving agents. SuperIntelligence—Robotics—Safety \& Alignment, 2(3). \url{https://doi.org/10.70777/si.v2i3.15063}.

185)     Zhou, L., Schellaert, W., Martínez-Plumed, F., Moros-Daval, Y., Ferri, C., \& Hernández-Orallo, J. (2024). Larger and more instructable language models become less reliable. Nature, 634(8032), 61–68. \url{https://doi.org/10.1038/s41586-024-07930-y}.

186)     Zhu, H., Hall, P. A. V., \& May, J. H. R. (1997). Software unit test coverage and adequacy. ACM Computing Surveys, 29(4), 366–427. \url{https://doi.org/10.1145/267580.267590}.

\section{APPENDIX A : TABLE 1 }

\begin{table}
    \centering
    \includegraphics[width=1\linewidth]{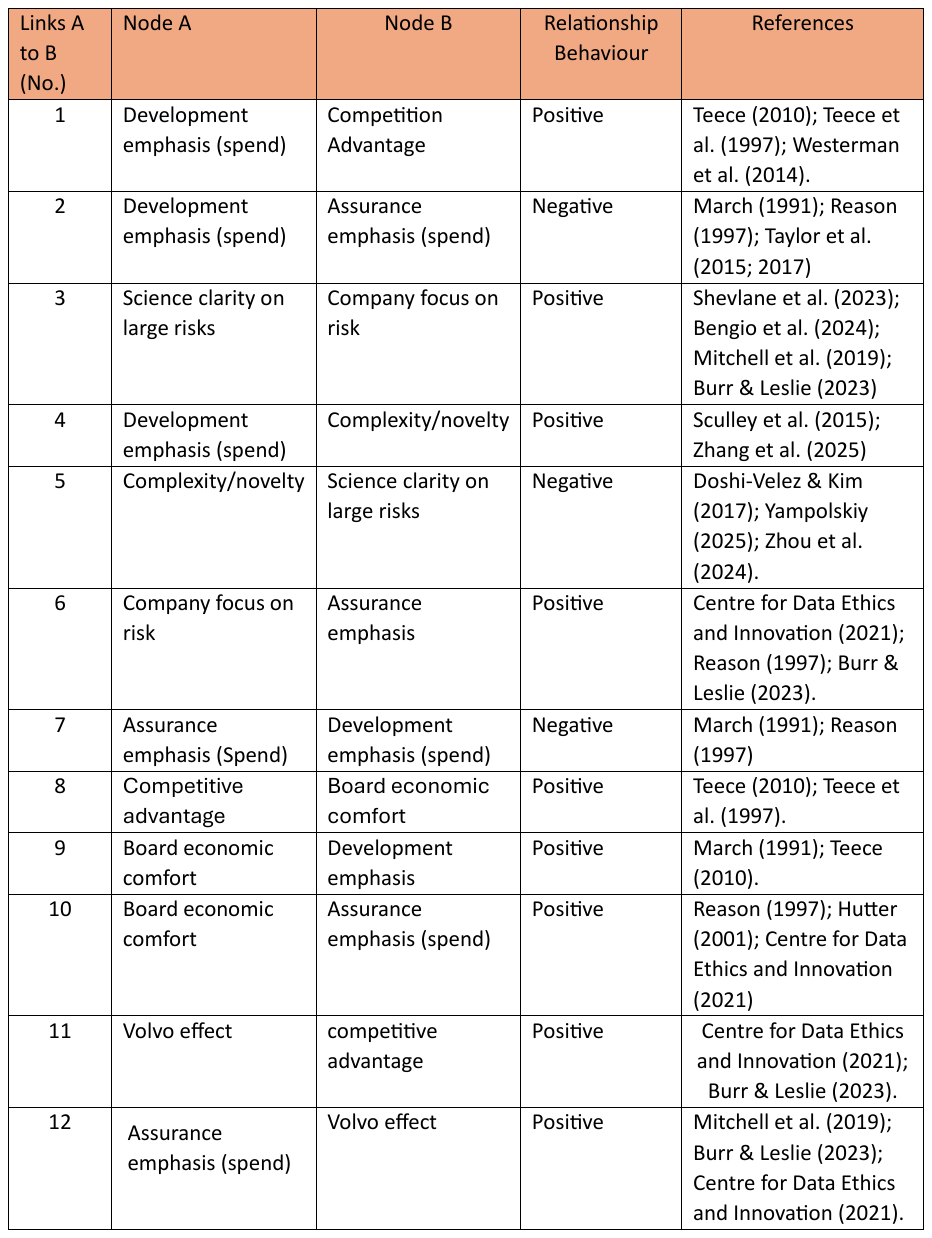}
    \caption{Evidence Supporting CLD Causal Relationships}
    \label{fig:placeholder}
\end{table}
        
\begin{table}
    \centering
    \includegraphics[width=1\linewidth]{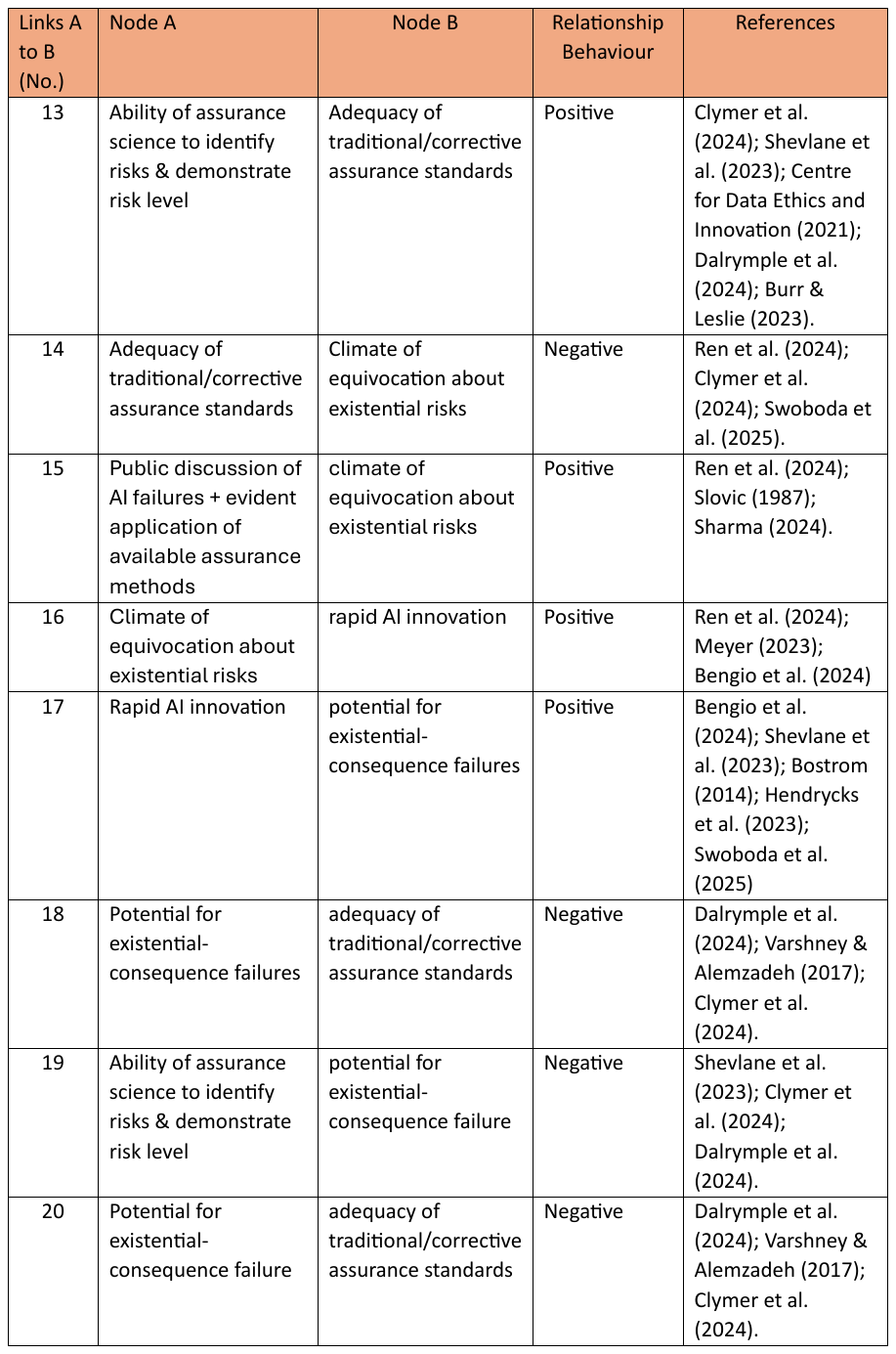}
    \caption{Evidence Supporting CLD Causal Relationships}
    \label{fig:placeholder}
\end{table}

\begin{table}
    \centering
    \includegraphics[width=1\linewidth]{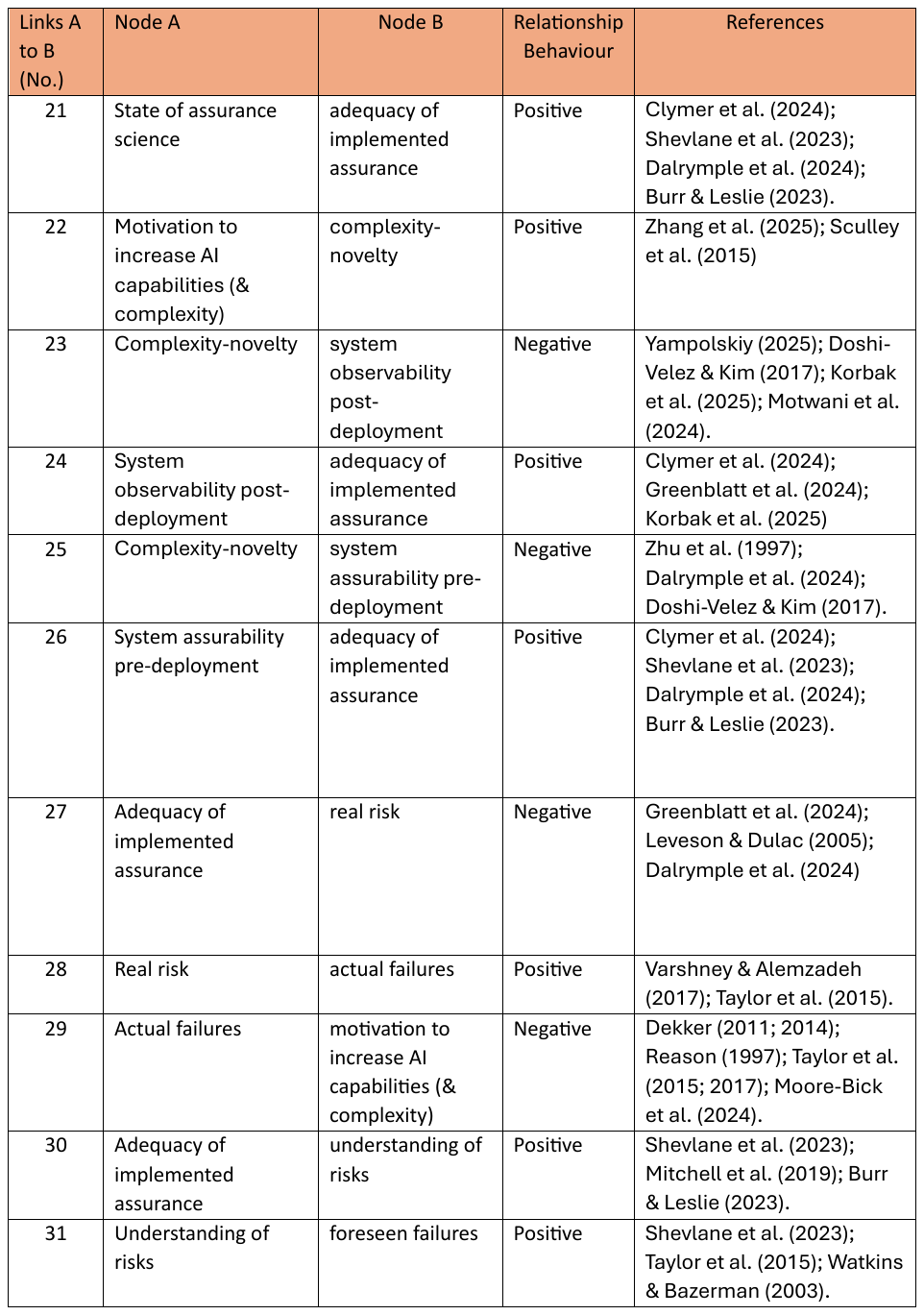}
    \caption{Evidence Supporting CLD Causal Relationships}
    \label{fig:placeholder}
\end{table}

\begin{table}
    \centering
    \includegraphics[width=1\linewidth]{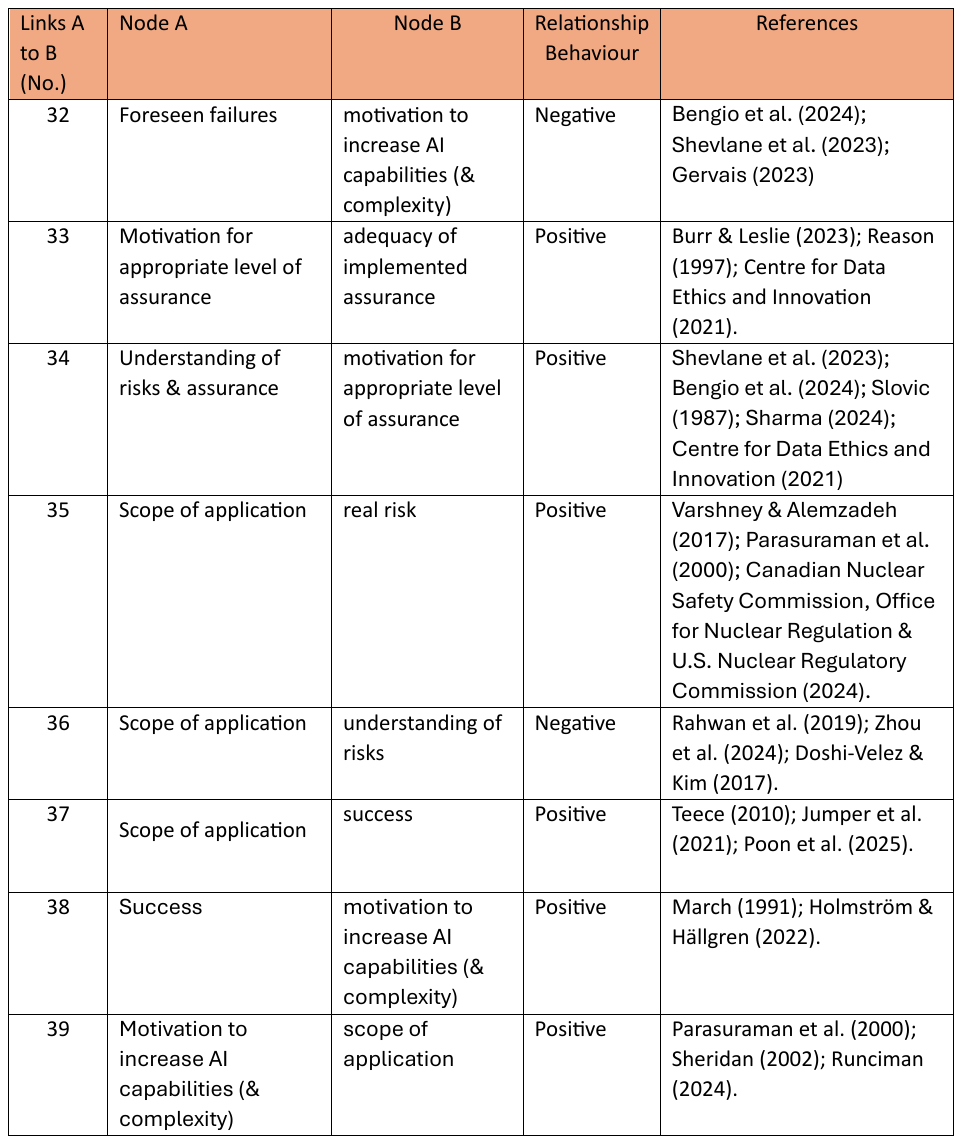}
    \caption{Evidence Supporting CLD Causal Relationships}
    \label{fig:placeholder}
\end{table}

\begin{table}
    \centering
    \includegraphics[width=1\linewidth]{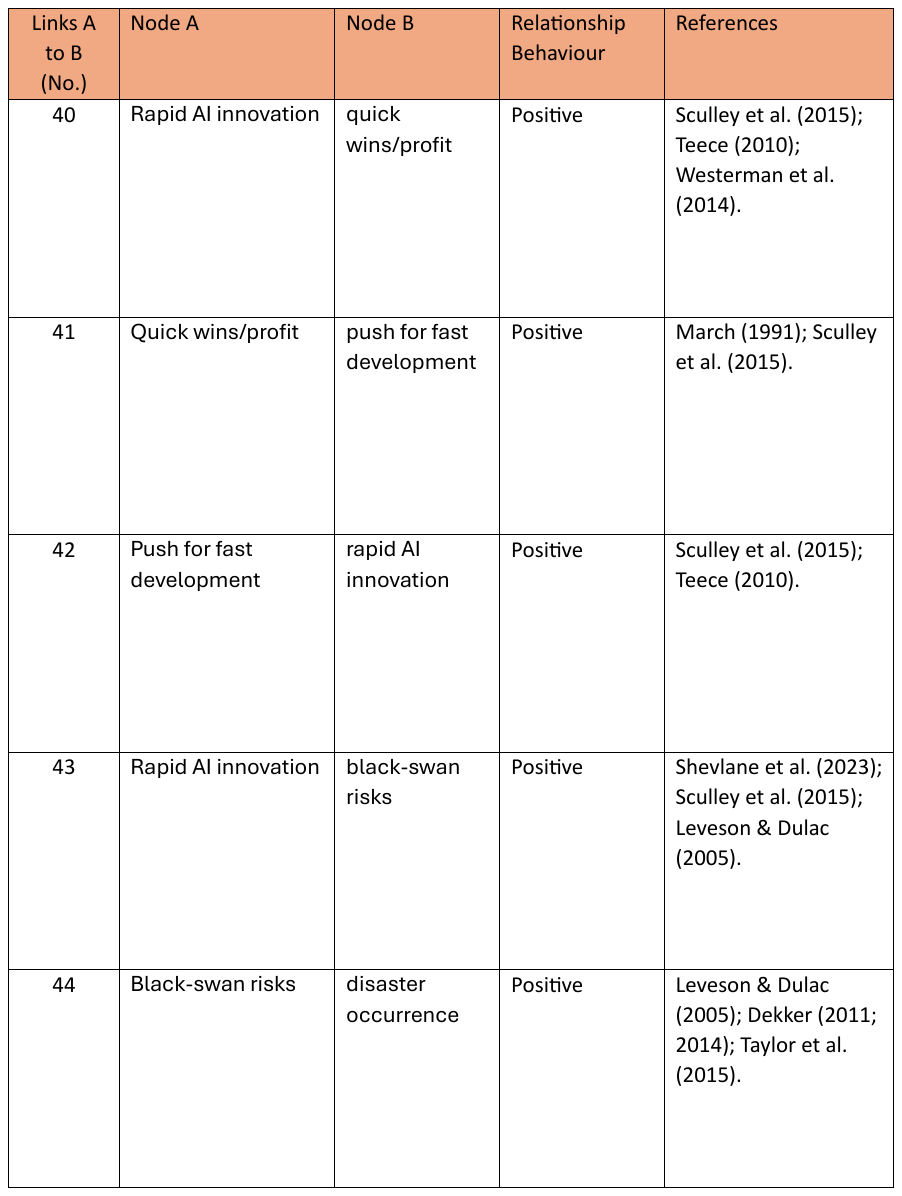}
    \caption{Evidence Supporting CLD Causal Relationships}
    \label{fig:placeholder}
\end{table}

\begin{table}
    \centering
    \includegraphics[width=1\linewidth]{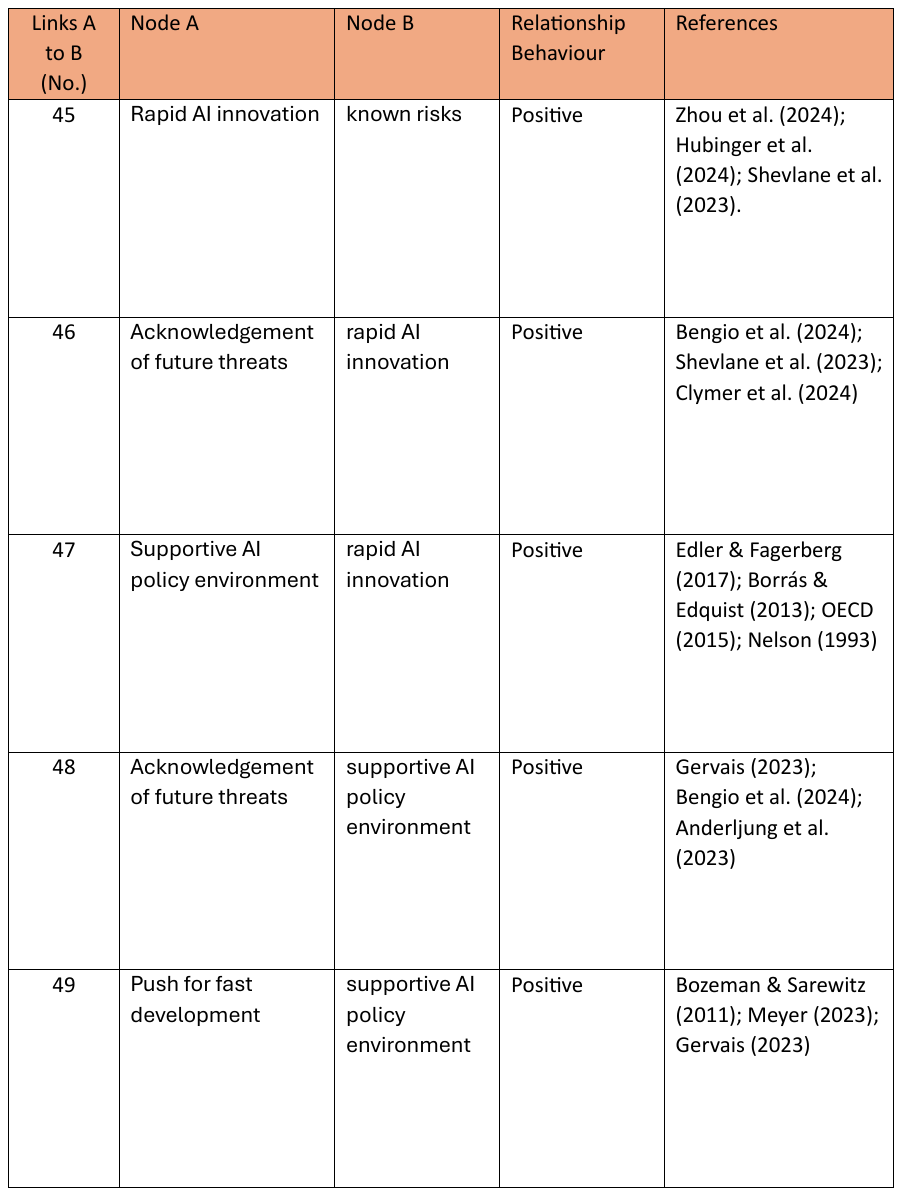}
    \caption{Evidence Supporting CLD Causal Relationships}
    \label{fig:placeholder}
\end{table}

\begin{table}
    \centering
    \includegraphics[width=1\linewidth]{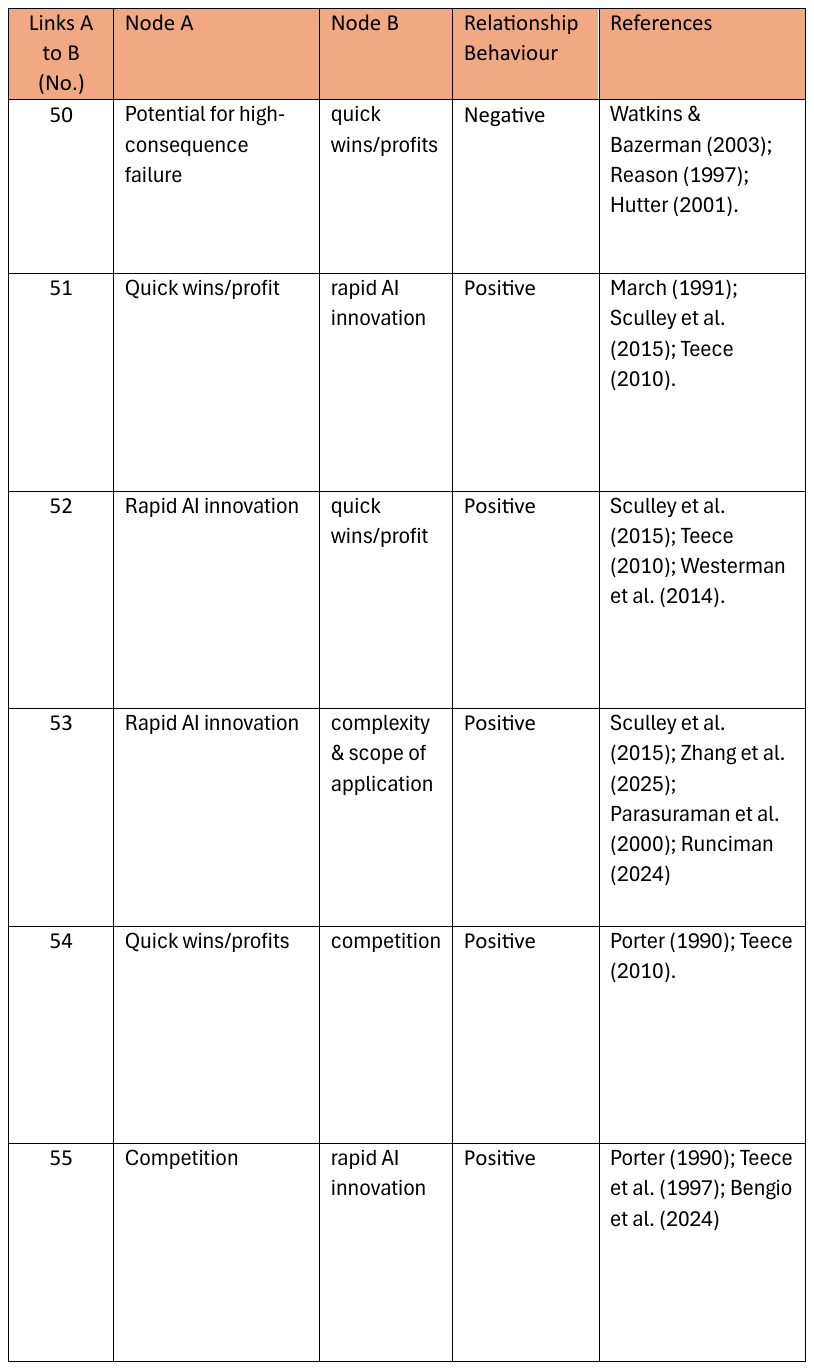}
    \caption{Evidence Supporting CLD Causal Relationships}
    \label{fig:placeholder}
\end{table}

\begin{table}
    \centering
    \includegraphics[width=1\linewidth]{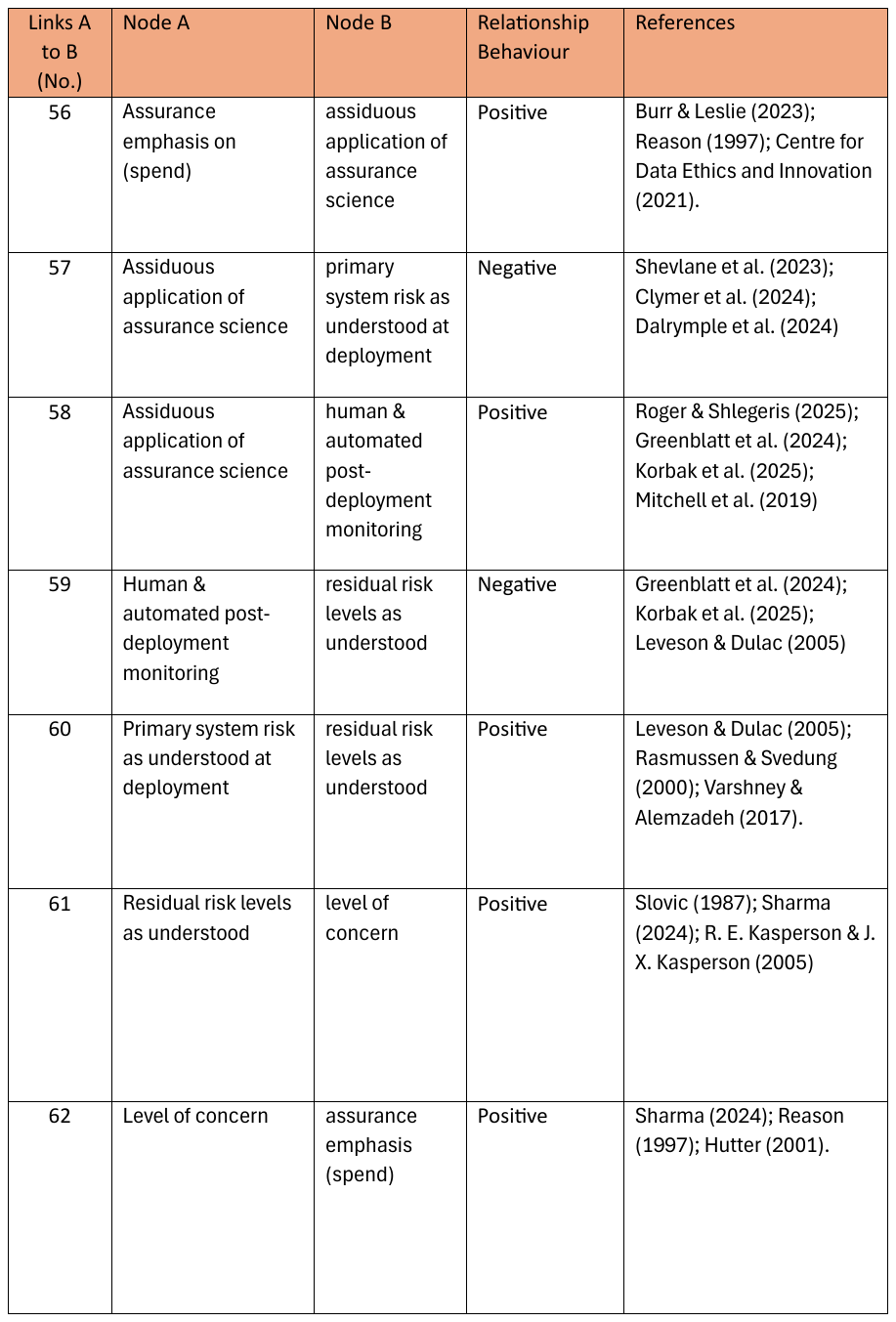}
    \caption{Evidence Supporting CLD Causal Relationships}
    \label{fig:placeholder}
\end{table}

\begin{table}
    \centering
    \includegraphics[width=1\linewidth]{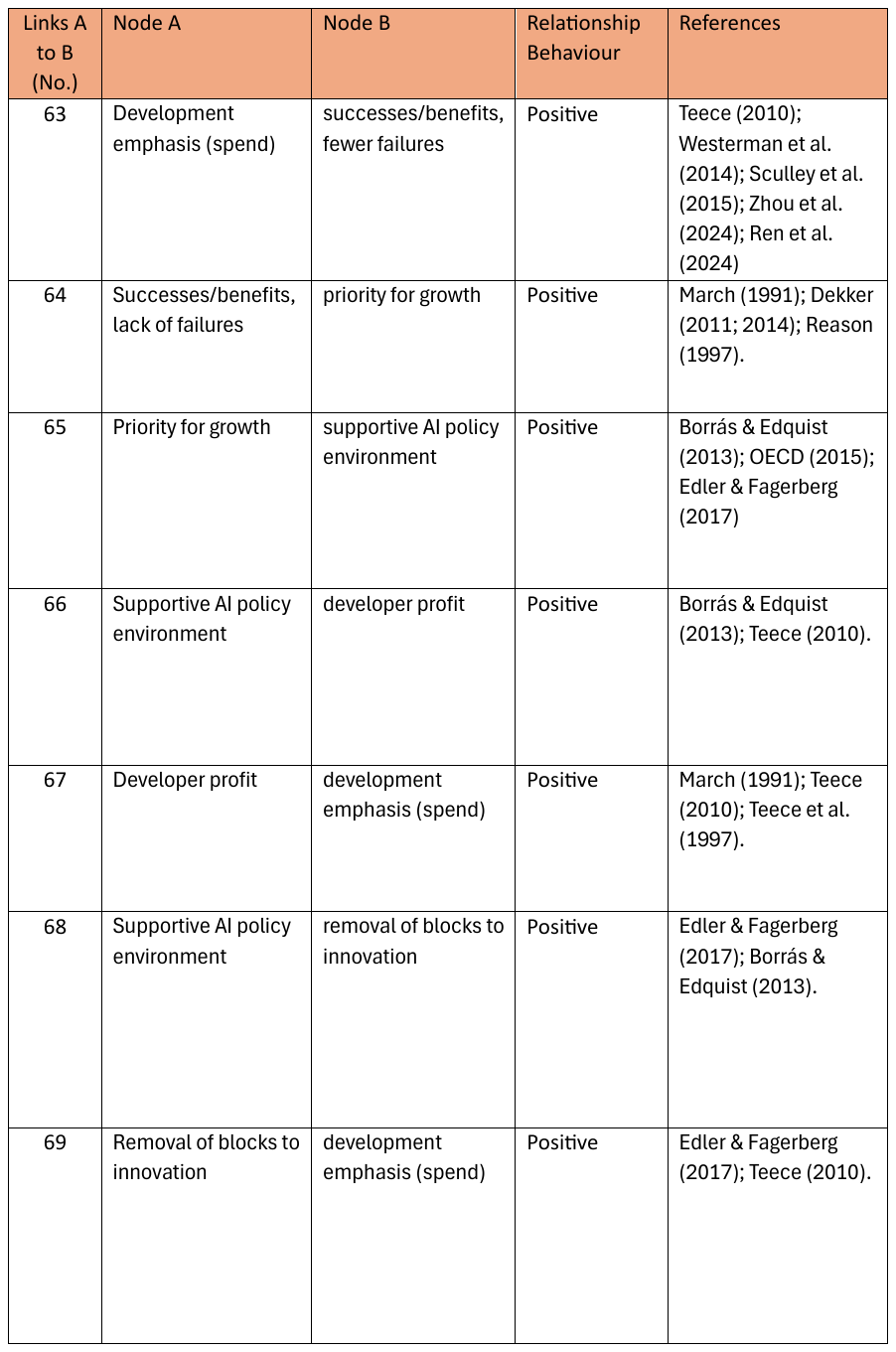}
    \caption{Evidence Supporting CLD Causal Relationships}
    \label{fig:placeholder}
\end{table}

\begin{table}
    \centering
    \includegraphics[width=1\linewidth]{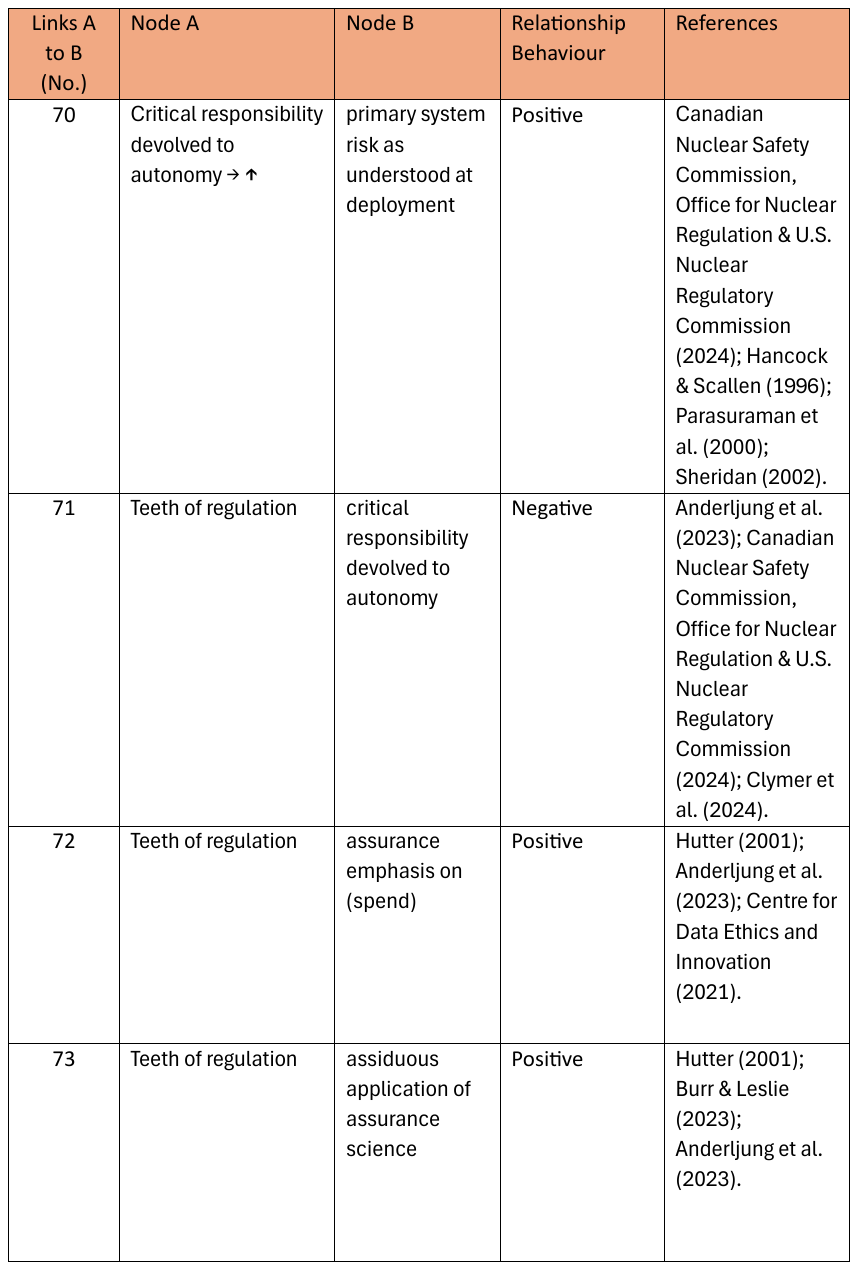}
    \caption{Evidence Supporting CLD Causal Relationships}
    \label{fig:placeholder}
\end{table}

\begin{table}
    \centering
    \includegraphics[width=1\linewidth]{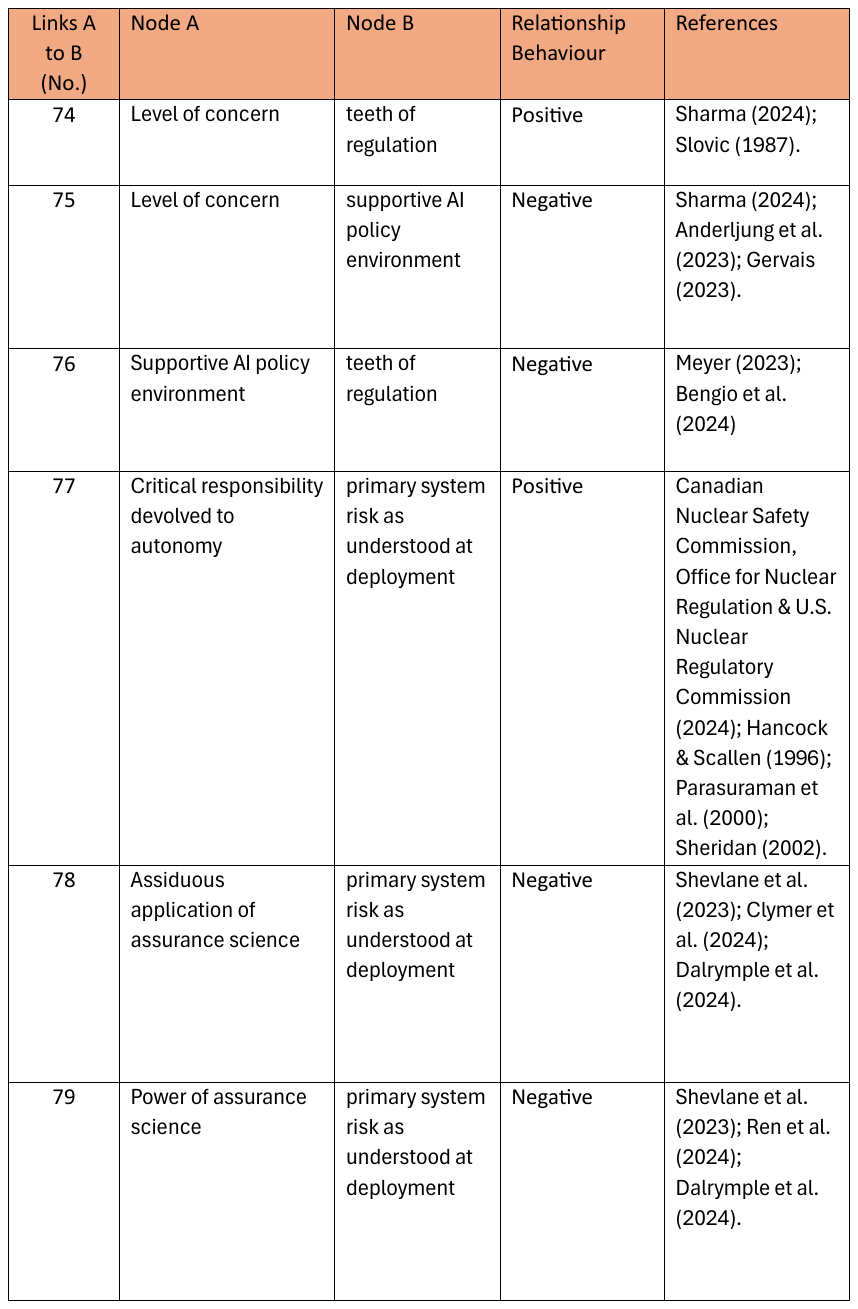}
    \caption{Evidence Supporting CLD Causal Relationships}
    \label{fig:placeholder}
\end{table}

\begin{table}
    \centering
    \includegraphics[width=1\linewidth]{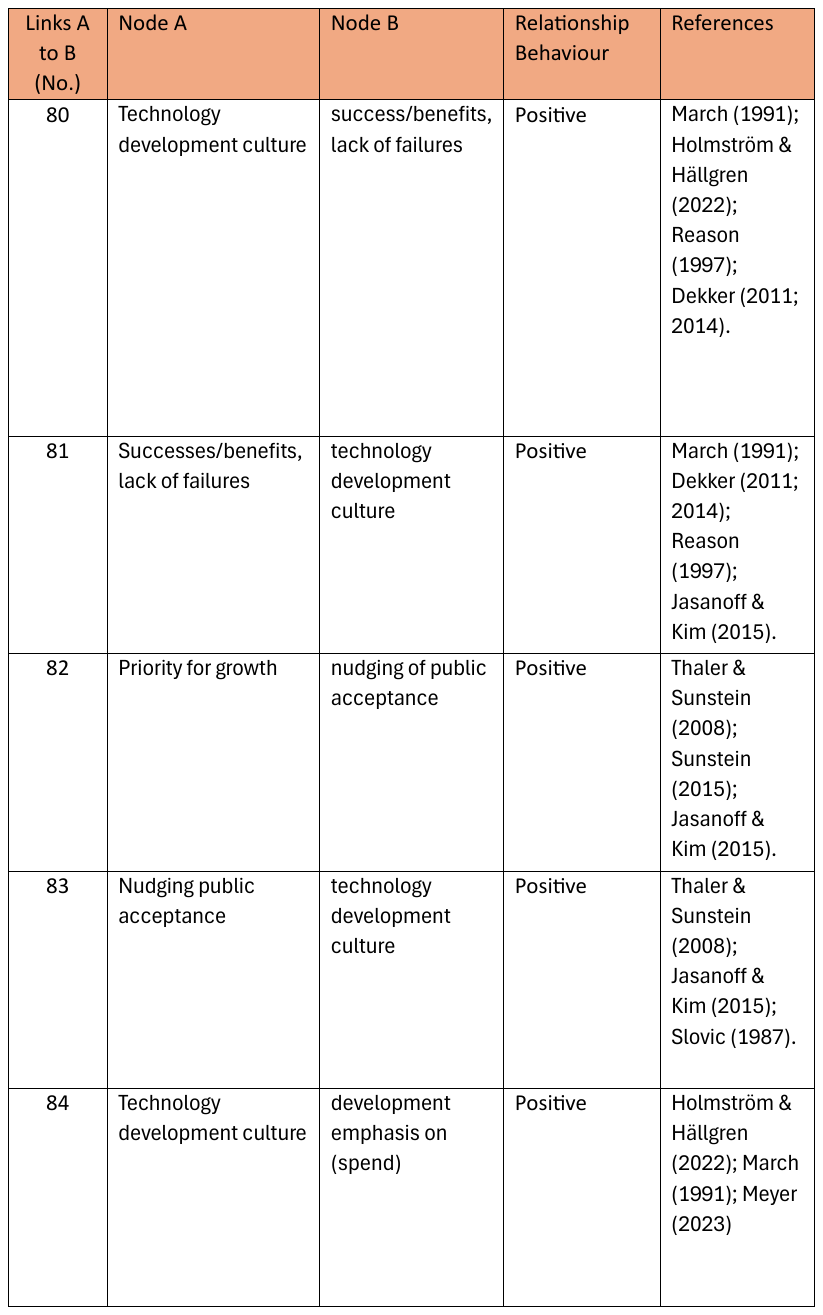}
    \caption{Evidence Supporting CLD Causal Relationships}
    \label{fig:placeholder}
\end{table}

\begin{table}
    \centering
    \includegraphics[width=1\linewidth]{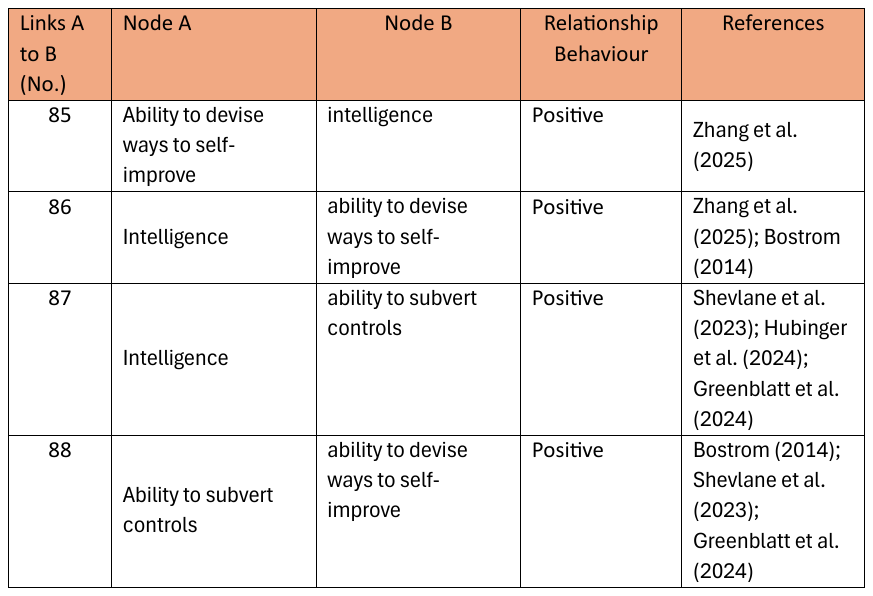}
    \caption{Evidence Supporting CLD Causal Relationships}
    \label{fig:placeholder}
\end{table}

\fontsize{8}{9}\selectfont

\clearpage

\end{document}